\documentclass[pdflatex,sn-mathphys-num]{sn-jnl}

\usepackage{amsmath,amssymb}
\usepackage{graphicx}
\usepackage{tikz}
\usepackage{longtable,array,booktabs}
\usepackage{seqsplit}
\usepackage{doi}
\hypersetup{bookmarksdepth=subsection}

\theoremstyle{thmstyleone}
\newtheorem{theorem}{Theorem}
\newtheorem{lemma}{Lemma}[section]
\newtheorem{cor}{Corollary}[section]
\newtheorem{prop}{Proposition}
\theoremstyle{thmstylethree}
\newtheorem{defn}{Definition}
\theoremstyle{thmstyletwo}

\makeatletter
\renewcommand\paragraph{\@startsection{paragraph}{4}{\z@}{-12pt \@plus -4pt \@minus-2pt}{-0.5em}{\paragraphfont}}
\makeatother

\renewcommand{\Re}{\operatorname{\mathfrak{Re}}}
\newcommand{\Rey}{\mathit{Re}}
\renewcommand{\Im}{\operatorname{\mathfrak{Im}}}
\newcommand{\cL}{\mathcal L}

\newcommand{\Notch}{\mathcal N}\newcommand{\W}{\mathcal W}\newcommand{\aN}{\alpha_N}\newcommand{\Rh}{\Rey_{\mathrm{high}}}\newcommand{\cK}{\mathcal K}

\begin{document}

\title[The critical Reynolds number of plane Poiseuille flow]{The critical Reynolds number of plane Poiseuille flow: existence, rigorous enclosure, and spectral stability below it}

\author*[1]{\fnm{Stephen J.} \sur{Walters}}\email{sjw1@utas.edu.au}
\author[1]{\fnm{Andrew P.} \sur{Bassom}}

\affil*[1]{\orgdiv{Mathematics}, \orgname{University of Tasmania}, \orgaddress{\city{Hobart}, \state{Tasmania}, \country{Australia}}}

\abstract{We give a computer-assisted proof that the critical Reynolds number of plane Poiseuille flow for the linear normal-mode problem exists, and we enclose it, together with the critical wavenumber and the wave speed of the neutral mode: $\Rey_c=5772.2218162096982371337\ldots$, in an interval of width about $10^{-20}$; the critical wavenumber is unique, and has value $\alpha_c=1.0205474492853335\ldots$, to within $5.6\cdot10^{-18}$; and the wave speed is $c_{r,c}=0.2640002604787984\ldots$. At criticality, the only eigenvalue on the imaginary axis is the Tollmien--Schlichting eigenvalue, which is simple and even. The proof shows that no wavenumber is unstable below the critical Reynolds number, a statement about the whole spectrum over an unbounded parameter region. It combines closed-form energy estimates at small and large wavenumbers, certified lower eigenvalue bounds by the Lehmann--Goerisch method with homotopies, a Lyapunov inertia argument for modified energy forms, and, near the critical point, a contour argument at complex parameters with Chebyshev interpolation. All bounds are decided by a small trusted checker in ball arithmetic and combined by an exact assembler. The computation was verified by calibrated adversarial review, independent checkers and a clean-room rebuild, and it can be repeated from the archived run in under a day on one computer.}



\maketitle

\section{Introduction}\label{sec:intro}

Plane Poiseuille flow, the pressure-driven flow $V(y)=1-y^2$ between two parallel plates, is the simplest shear flow that becomes linearly unstable. Its linear stability to two-dimensional normal modes is governed by the Orr--Sommerfeld equation~\cite{Orr1907,Sommerfeld1908}, and the question of whether, and at what Reynolds number, it becomes unstable has a long history. Heisenberg~\cite{Heisenberg1924} argued for instability on asymptotic grounds, Lin~\cite{Lin1945} gave the first convincing asymptotic theory, and Thomas~\cite{Thomas1953} found numerically a
critical Reynolds number of about 5780. In 1971 Orszag~\cite[p.~697]{Orszag1971}, using a Chebyshev tau method, obtained
\[
  \Rey_c=5772.22,\qquad \alpha_c=1.02056\pm0.00001,
\]
which has been widely accepted as the reference value ever since~\cite{DrazinReid2004,SchmidHenningson2001}; later computations of the critical point~\cite{ChockSchechter1973} agree with it, and the spectrum has since been computed with the Chebyshev tau--QZ method~\cite{Dongarra1996} and in arbitrary-precision arithmetic~\cite{Dondl2025}. By Squire's theorem~\cite{Squire1933}, $\Rey_c$ is also the critical Reynolds number for three-dimensional normal modes.

In experiments, transition to turbulence typically occurs well below $\Rey_c$, a fact now understood through the non-normality of the linearised operator~\cite{Reddy1993,Trefethen1993}. The critical point of the normal-mode problem nevertheless remains a basic quantity of hydrodynamic stability theory, and a standard benchmark for numerical methods. Every value of it so far, however, rests on floating-point computation: none comes with a proof.

\paragraph{Rigorous results} Rigorous results on this problem are of two kinds. Analytic results describe the neutral curve asymptotically, as $\Rey\to\infty$. Grenier, Guo and Nguyen~\cite{GGN2016} proved instability of general symmetric channel flows in a band of wavenumbers between the classical asymptotic branches of the neutral curve, $\alpha\sim\Rey^{-1/7}$ and $\alpha\sim\Rey^{-1/11}$. Almog and Helffer~\cite{AlmogHelffer2026} proved, for symmetric disturbances, stability with uniform resolvent bounds for wavenumbers below and above that band, up to narrow margins near its edges. Li, Wang and Zhang~\cite{LiWangZhang2026} gave a rigorous version of the classical picture of Heisenberg and Lin in the Tollmien--Schlichting regime: a unique neutral curve with its two branches, simple neutral eigenvalues crossing the axis transversally, and the bifurcation of travelling waves from the flow at the neutral points. These results are asymptotic, for sufficiently large Reynolds numbers, and do not reach $\Rey\approx5772$. Computer-assisted proofs for the Orr--Sommerfeld problem were pioneered by Watanabe, Plum, Nakao and their colleagues, within the verification methods surveyed in~\cite{NPW2019}. Watanabe, Plum and Nakao~\cite{WPN2009} gave the first computer-assisted proof of instability of plane Poiseuille flow, at $(\Rey,\alpha)=(5775,1.02)$; Watanabe, Nagatou, Plum and Nakao~\cite{WNPN2011} proved stability at $(2500,1.019)$; and the same group developed verified eigenvalue exclosures for such non-self-adjoint problems~\cite{WNPN2014} and quantitative estimates of resolvent norms by Galerkin approximation~\cite{Kinoshita2026}. Lahmann and Plum~\cite{LP}, for the Blasius profile, introduced the eigenvalue enclosures and the form of the Lehmann--Goerisch method on which the present proof rests. Brown, Langer, Marletta, Tretter and Wagenhofer~\cite{BLMTW2010} proved stability at $(5772.221817,1.020551)$ and instability at $(5772.221818,1.020551)$, which brackets the neutral curve to $10^{-6}$ at that one wavenumber and shows that $\Rey_c\le5772.221818$. These results concern individual parameter points, or a bracket at one wavenumber.

None of these results determines the critical point. To do so one must show that \emph{no} wavenumber $\alpha>0$ is unstable below a given Reynolds number, a statement about the whole spectrum, over a whole unbounded region of parameters. Watanabe and colleagues have also obtained computer-assisted results toward the critical Reynolds number, by their own verification methods, in work
presented at conferences~\cite{WatanabeReCAP2022} and now being written up (Section~\ref{sec:discussion}).

\paragraph{The result} We prove that the critical Reynolds number of plane Poiseuille flow exists and determine it,
together with the critical wavenumber, which is unique, and the wave speed of the neutral mode: $\Rey_c$ to 23
significant digits, and $\alpha_c$ and $c_{r,c}$ to 17 and 16, every digit certified (Theorem~\ref{thm:main}
and~\eqref{eq:digits}). More precisely (Theorem~\ref{thm:main}), every unstable point with $\Rey\le\Rh=5772.221816209698237133758566401709+10^{-24}$ lies in a box of width about $8.5\cdot10^{-13}$ in $\alpha$ and $10^{-20}$ in $\Rey$; the critical point lies in that box and is unique, with $\alpha_c$ within $5.6\cdot10^{-18}$ of the box's centre; and the neutral mode at the critical Reynolds number is the Tollmien--Schlichting mode, simple and even. To our knowledge this is the first published rigorous enclosure of the critical point itself, as distinct from points on or near the neutral curve. It agrees with Orszag's value of $\Rey_c$ to all the digits he gave, but places $\alpha_c$ about $2.6\cdot10^{-6}$ below his stated interval for it.

\paragraph{The method} The proof covers the region $\{\alpha>0,\ 0<\Rey\le\Rh\}$ piece by piece. For very small and very large $\alpha$, stability follows in closed form from the energy method with explicit Poincar\'e constants. In the rest of the region, away from the critical point, it follows from two kinds of certified bound: the energy method itself, which covers a whole half-infinite column of parameters from one certified eigenvalue bound, and a family of modified energy forms, which count the eigenvalues in a half-plane by a Lyapunov inertia argument and cover the parameter plane in rectangles. Near the critical point, where the Tollmien--Schlichting eigenvalue crosses the imaginary axis, we isolate it inside a fixed contour, uniformly over complex neighbourhoods of the parameters, so that it becomes a holomorphic function of $(\alpha,\Rey)$, and bound it by Chebyshev interpolation from certified enclosures at finitely many points. The lower eigenvalue bounds throughout come from the Lehmann--Goerisch method~\cite{Lehmann1963,BehnkeGoerisch1994}, in
the form of Lahmann and Plum~\cite{LP}, combined with homotopies from problems whose eigenvalues are known.

All the certified bounds are decided by a small trusted checker, in ball arithmetic~\cite{Arb}, from certificates
written by untrusted generators, and an assembler combines the decisions in exact rational arithmetic. The run of
record, with every input and output, is archived~\cite{bundle}, and the trusted programs have been rebuilt from the
archive, with a small supplement checked against the archive's own hashes, and the whole check reproduced exactly.

\paragraph{How the work was done} Following a quad-precision numerical determination of the critical values \cite{AuthorQuad}, we wondered whether this could be made rigorous, perhaps with interval arithmetic and a calculated bound on the spectral truncation error. Perhaps unsurprisingly, it turned out to require far more mathematics and careful numerics, dealing with entire regions of parameter space, rather than merely pointwise calculations. The code, the proofs and much of the text were drafted with the assistance of large language models (LLMs), under the authors' direction; Section~\ref{sec:verification} describes how the work was organised and verified, and the statement at the end of the paper gives specific details on the LLM involvement.

\paragraph{Outline} Section~\ref{sec:setting} sets out the problem and Section~\ref{sec:main} states the main
theorem. Section~\ref{sec:strategy} explains the strategy of the proof. Sections~\ref{sec:ends}--\ref{sec:coverage}
treat the region away from the critical point: the analytic ends, the energy columns, the Lyapunov cells, and their
assembly into a cover. Section~\ref{sec:window} treats the neighbourhood of the critical point and completes the
proof. Section~\ref{sec:computation} describes the computation, Section~\ref{sec:verification} how it was verified,
and Section~\ref{sec:limits} lists what rests on the run rather than on code. Full details of every lemma are in the
technical record~\cite{proofrecord}.

\section{Setting}\label{sec:setting}

\paragraph{The flow and its perturbations} We consider plane Poiseuille flow between walls at $y=\pm1$ which has the velocity profile
$V(y)=1-y^2$, non-dimensionalised by the centreline velocity and the half-width; $\Rey$ is the Reynolds number on
these scales. Two-dimensional perturbations are described by the streamfunction
\[
  \psi(x,y,t)=u(y)\,e^{i\alpha(x-ct)},\qquad \alpha>0,
\]
whose velocity is $(\psi_y,-\psi_x)$. No-slip and no-penetration requirements at the walls give the clamped conditions
\[
  u(\pm1)=u'(\pm1)=0 .
\]
Note that by Squire's theorem, an oblique three-dimensional normal mode gives an unstable two-dimensional mode at a smaller Reynolds number, implying that the critical Reynolds number of the linear normal-mode problem is attained by two-dimensional modes. This fact serves only to interpret the result; the theorem itself concerns the two-dimensional problem.

\paragraph{The eigenvalue problem} Write $D=d/dy$ and $\tilde\Delta=-D^2+\alpha^2$, and define the operator $P$,
which carries the base flow, and the Orr--Sommerfeld operator $T$ by
\[
  P=V\tilde\Delta+V'',\qquad T=\tilde\Delta^2+i\alpha\Rey\,P .
\]
Substituting $\psi$ into the linearised Navier--Stokes equations gives the Orr--Sommerfeld equation
$(V-c)(u''-\alpha^2u)-V''u=(u''''-2\alpha^2u''+\alpha^4u)/(i\alpha\Rey)$. Multiplying by $i\alpha\Rey$, it becomes
\begin{equation}\label{eq:OS}
  Tu=\mu\,\tilde\Delta u,\qquad u\in\mathcal D:=H^4\cap H_0^2(-1,1),\qquad \mu=i\alpha\Rey\,c .
\end{equation}
Here $H_0^2(-1,1)$ is the space of $H^2$ functions that satisfy the clamped conditions; we call it the clamped space. The wave speed of a mode is $c_r=\Im\mu/(\alpha\Rey)$, and its amplitude varies in time as $e^{-\mu t/\Rey}$, decaying if $\Re\mu>0$ and growing if $\Re\mu<0$.

\begin{defn}\label{def:stable}
A point $(\alpha,\Rey)$ is \emph{stable} if every eigenvalue of \eqref{eq:OS} has $\Re\mu>0$, and \emph{unstable}
if some eigenvalue has $\Re\mu\le0$. In particular, a point with a neutral mode ($\Re\mu=0$) counts as unstable.
\end{defn}

\paragraph{The spectrum} Although \eqref{eq:OS} is a pencil rather than a standard eigenvalue problem, it can be recast as one. Writing $\tilde\Delta_D$ for $\tilde\Delta$ with Dirichlet conditions, we define $\cL=\tilde\Delta_D^{-1}T$ on
$X=H^2\cap H_0^1$ with domain $\mathcal D$. Then for real $\alpha>0$ and $\Rey$, $\cL$ is closed and has a compact resolvent. Hence~\cite[III~\S6.8, Thm~6.29]{Kato} its spectrum consists of isolated eigenvalues, each of finite algebraic multiplicity, accumulating at no finite point; these eigenvalues, together with their Jordan chains are precisely those of \eqref{eq:OS}. The proofs are standard; details are in the technical record~\cite{proofrecord}; see also~\cite{LangerTretter1997}. How eigenvalues inside a fixed contour
depend on complex $(\alpha,\Rey)$ is needed only in the window, and is treated there.

\paragraph{Parity} As $V$ is even, the reflection $y\mapsto-y$ commutes with $T$ and $\tilde\Delta$. Each eigenspace, and each space of generalised eigenvectors, therefore splits into even and odd parts, with the algebraic multiplicities of the two parts adding up to the total. We write
\[
  H_s=H_0^2(-1,1)\cap\{\text{parity }s\},\qquad s\in\{e,o\},
\]
and treat the two sectors separately: a point is stable if it is stable in both sectors, that is, if $\Re\mu>0$ holds for every eigenvalue with an eigenfunction in $H_e$, and for every one with an eigenfunction in $H_o$. It turns out that the Tollmien--Schlichting mode, which becomes unstable first, is even.

\paragraph{Coordinates} The theorem and the window are stated in $(\alpha,\Rey)$. For the bulk we use
\[
  x=\alpha^2,\qquad a=\alpha\Rey .
\]
This $x$ is a parameter, unrelated to the streamwise coordinate $x$ of the streamfunction $\psi$.
The energy form of Section~\ref{sec:ends} depends on $\alpha$ only through $x$ and on $\Rey$ only through $a$. The energy form is increasing in $x$ and affine in $a$ (Section~\ref{sec:ecol}). In these coordinates the region to be certified, $\{\alpha>0,\ 0<\Rey\le\Rh\}$, is the wedge
\[
  \{(x,a):\ x>0,\ 0<a\le\sqrt x\,\Rh\},
\]
whose top edge grows without bound as $x\to\infty$ and tends to $0$ as $x\to0$ (Figure~\ref{fig:plane}).

\paragraph{Notation} $\langle f,g\rangle=\int_{-1}^1f\bar g\,dy$, linear in the first argument, and
$\|f\|^2=\langle f,f\rangle$. For Hermitian matrices, $A\succ0$ means positive definite. A \emph{dyadic} number is one of the form $M\cdot2^E$ for integers $M$ and $E$; all numbers in certificates and in the plan are dyadic, allowing for exact representation, except the decimal constants of the box (Section~\ref{sec:main}), which the assembler reads as exact rationals and the checker encloses in balls.

\section{The main result}\label{sec:main}

All constants below are exact. The reference point $(\aN,\Rey_N)$ is given by the decimals
\begin{align*}
\aN &= 1.020547449285333506249464006641348,\qquad \\
  \Rey_N &= 5772.221816209698237133758566401709,
\end{align*}

and we set
\begin{align*}
  \Rh&=\Rey_N+10^{-24},\qquad w=30591\cdot2^{-56}\approx4.2454\cdot10^{-13},\qquad \\
  W&=756\cdot2^{-76}\approx1.0006\cdot10^{-20},\qquad \Rey_{\rm low}=\Rh-W .
\end{align*}

\begin{theorem}\label{thm:main}
For plane Poiseuille flow and the two-dimensional Orr--Sommerfeld problem \eqref{eq:OS}:
\begin{enumerate}
\item[(1)] \emph{(Box.)} If $\alpha>0$, $0<\Rey\le\Rh$ and $(\alpha,\Rey)$ is unstable, then $|\alpha-\aN|<w$ and
$\Rey>\Rey_{\rm low}$.
\item[(2)] \emph{(Instability at $\Rh$.)} The point $(\aN,\Rh)$ is unstable: it has an even eigenvalue with
$\Re\mu\le-7.6458\cdot10^{-27}$.
\item[(3)] \emph{(Critical point.)} The critical Reynolds number
\[
  \Rey_c=\min\{\Rey>0:\ (\alpha,\Rey)\text{ is unstable for some }\alpha>0\}
\]
exists and satisfies $\Rey_{\rm low}<\Rey_c\le\Rh$. Every critical wavenumber $\alpha_c$, that is, every $\alpha_c>0$ with
$(\alpha_c,\Rey_c)$ unstable, satisfies $|\alpha_c-\aN|<w$.
\item[(4)] \emph{(Neutral mode and wave speed.)} At every critical point $(\alpha_c,\Rey_c)$:
\begin{itemize}
\item exactly one eigenvalue, counted with algebraic multiplicity, has $\Re\mu\le0$;
\item this eigenvalue is $i\omega_c$ with $\omega_c>0$; it is algebraically simple, and its eigenfunction is even
(the Tollmien--Schlichting mode);
\item every other even eigenvalue has $\Re\mu>230$, and every odd eigenvalue has $\Re\mu>0$;
\item the wave speed $c_{r,c}=\omega_c/(\alpha_c\Rey_c)$ satisfies
\[
  2.6400026047852925793\cdot10^{-1}\ \le\ c_{r,c}\ \le\ 2.6400026047906762874\cdot10^{-1}
\]
(which is refined in part~(6)).
\end{itemize}
\item[(5)] \emph{(Uniqueness and localisation.)} The critical wavenumber is unique: there is exactly one $\alpha_c>0$
with $(\alpha_c,\Rey_c)$ unstable, and
\[
  |\alpha_c-\aN|\le5.58\cdot10^{-18}.
\]
\item[(6)] \emph{(Wave speed, refined.)} The wave speed of the neutral mode satisfies
\[
  2.6400026047879843980\cdot10^{-1}\ \le\ c_{r,c}\ \le\ 2.6400026047879844688\cdot10^{-1}.
\]
\end{enumerate}
\end{theorem}

The bounds on $c_{r,c}$ are computed in exact rational arithmetic: a certified enclosure of $\Im\mu$ for the
Tollmien--Schlichting eigenvalue over the closure of the box of part~(1) is divided by the largest and the smallest value of
$\alpha\Rey$ on the box, with the results rounded outward to 20 significant digits. Parts~(5) and~(6) follow from the same enclosures,
by a further exact computation described in Section~\ref{sec:unique}. Part~(4) follows from the run of record
alone; the refined bound of part~(6) was obtained afterwards, from the same certified enclosures, together with the
localisation of the critical wavenumber in part~(5), on which it depends.

\paragraph{What the theorem says in digits} Parts (1)--(3) place the critical point in a box of width $2w\approx8.5\cdot
10^{-13}$ in $\alpha$ and $W\approx10^{-20}$ in $\Rey$, and part~(5) narrows the $\alpha$-range to
$[\aN-\delta,\aN+\delta]$ with $\delta\le5.58\cdot10^{-18}$. Hence
\begin{equation}\label{eq:digits}
\begin{gathered}
  \Rey_c = 5772.2218162096982371337\ldots,\\
  \alpha_c = 1.0205474492853335\ldots,\\
  c_{r,c}=0.2640002604787984\ldots,
\end{gathered}
\end{equation}
with every digit shown certified. The interval for $c_{r,c}$ in part~(4) has width about $5.4\cdot10^{-13}$, and that
in part~(6) about $7.1\cdot10^{-18}$.

\paragraph{Scope}
\begin{itemize}
\item The theorem is a statement about the two-dimensional problem.
\item By Definition~\ref{def:stable}, a neutral mode is classed as unstable. Part~(1) therefore excludes neutral modes outside the box, and part~(3) is a minimum, not merely an infimum.
\item The range considered is $0<\Rey\le\Rh$.
\item The critical wavenumber is unique (part~(5)); it is not claimed that $\aN$ itself is critical, only that
$\alpha_c$ lies within $5.58\cdot10^{-18}$ of it.
\end{itemize}

\paragraph{How the parts depend on each other} Part~(1) is the main computational result: every unstable point with
$\Rey\le\Rh$ lies in the box. Part~(2) shows that at least one unstable point with $\Rey\le\Rh$ exists. Together with
the fact that, on the closure of the box, the unstable points are those where the continuous function
$\Re\lambda_\Gamma$ is $\le0$, where $\lambda_\Gamma$ is the Tollmien--Schlichting eigenvalue, followed inside a fixed contour $\Gamma$ (Section~\ref{sec:strategy}), and so form a closed set, they give part~(3). Part~(4) rests on a certified
count of the even eigenvalues near the box, together with an enclosure of the Tollmien--Schlichting eigenvalue on it.
Parts~(5) and~(6) add a certified lower bound on the curvature of $\Re\lambda_\Gamma$ in $\alpha$ over the box, obtained from
the same enclosures.

\section{Strategy of the proof}\label{sec:strategy}

\begin{figure}
\includegraphics[width=\textwidth]{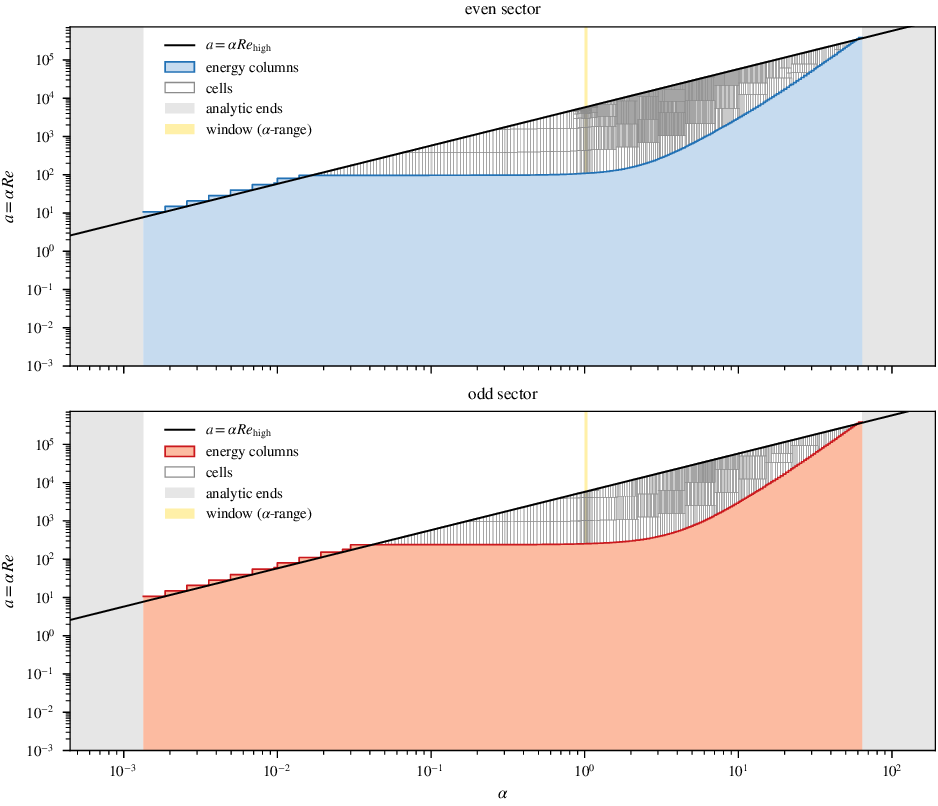}

  \caption{The region to be certified in the coordinates $(\alpha, a) = (\alpha, \alpha \Rey)$. The even sector is shown at the top and the odd sector at the bottom. Every point in the region below the line $a = \alpha \Rh$, outside the notch, must be shown stable. The analytic ends, stable in closed form, are shown in grey. The coloured shading indicates the union of the energy columns, 234 even (top, blue) and 210 odd (bottom, red). The columns start at $a = 0$ but are drawn from $a = 10^{-3}$. The grey outlines are the edges of the Lyapunov cells that cover the rest of the region, 2393 in the even sector, 633 odd. The gold line indicates the $\alpha$-range of the window, $|\alpha - \alpha_N| \leq A \approx 0.0200$, which contains the notch. There the cover is completed by the shifted cells (both sectors) and, in the even sector above $\Rey = \Rh - 43$, by the contour rings and interpolation cells; these are not shown here. Both axes are logarithmic.} \label{fig:plane}
\end{figure}

The core of the proof is part~(1) of Theorem~\ref{thm:main}, established by exclusion. The region
$\{\alpha>0,\ 0<\Rey\le\Rh\}$, apart from the small notch
\[
  \Notch=(\aN-w,\aN+w)\times(\Rey_{\rm low},\Rh],
\]
is divided into pieces, and on each piece we show, sector by sector, that no eigenvalue has $\Re\mu\le0$. The notch
is exactly the box of part~(1). Parts~(2)--(4) are then statements about the notch alone. In Figure~\ref{fig:plane}, we show the columns and cells of the bulk, and the $\alpha$-range of the window, which contains the notch; the notch itself is far too small to be seen at that scale.

\paragraph{Two kinds of region} Away from the critical point, every eigenvalue in both sectors satisfies $\Re\mu>0$, and it suffices to show this with some margin; we call this region the \emph{bulk}. Near the critical point  this approach breaks down. There the Tollmien--Schlichting eigenvalue crosses the imaginary axis, so no margin is available there and the eigenvalue must be
followed instead. This region is the \emph{window}
\[
  \W=[\aN-A,\aN+A]\times[\Rh-43,\Rh],\qquad A\approx0.0200,
\]
and within it only the even sector needs special treatment. The bulk is handled in the coordinates $(x,a)=(\alpha^2,\alpha\Rey)$, and the window in $(\alpha,\Rey)$.

\paragraph{The bulk} Three kinds of piece cover the bulk, in both sectors.
\begin{enumerate}
\item \emph{Analytic ends} (Section~\ref{sec:ends}). For $x\le x_L$ ($\alpha\lesssim1.34\cdot10^{-3}$) and $x\ge x_R$
($\alpha\gtrsim63.9$), every point with $\Rey\le\Rh$ is shown to be stable, using the energy method with explicit Poincar\'e constants. Four exact inequalities are sufficient to prove this.
\item \emph{Energy columns} (Section~\ref{sec:ecol}). A certified lower bound on the lowest eigenvalue of the energy
form at one corner $(x_0,a_e)$ proves stability on the whole column $[x_0,\infty)\times[0,a_e]$. The lower part of the wedge is covered by 444 such columns.
\item \emph{Lyapunov cells} (Section~\ref{sec:cells}). Above the columns the energy method is too weak, and we use a modified form
\[
  F^\sigma(u)=\Re\big\langle(T-\sigma\tilde\Delta)u,\ Gu\big\rangle,
\]
in which $G$ is the identity plus a finite-rank Hermitian correction constructed from a few approximate eigenfunctions. When $F^\sigma>0$ on a sector, the number of eigenvalues of that sector with $\Re\mu\le\sigma$ is at most the number of negative directions of $G$. A \emph{plain} cell has $\sigma=0$ and a positive $G$, so it proves stability. A cell certificate establishes $F^\sigma>0$ on an entire rectangle $[x_0,x_0+D]\times[a_1,a_2]$, from bounds at its four corners and an exact expansion in $x$. The 3026 plain cells fill the rest of the bulk up to the top of the region.
\end{enumerate}
An exact coverage test, in rational arithmetic, confirms that these pieces leave no gap in either sector between $x_L$ and $x_R$. In the even sector the bulk stops at $\Rey=\Rh-43$ over the window's range of $\alpha$; the window covers the region above that.

\paragraph{The window} In the window we follow the even eigenvalue that becomes unstable (Section~\ref{sec:window}).
\begin{enumerate}
\item \emph{Shifted cells.} Lyapunov cells with shift $\sigma=230$ cover the window. The 11 even cells allow at most one negative direction, so at every point at most one even eigenvalue has $\Re\mu\le230$. The 11 odd cells have none, so no odd eigenvalue has $\Re\mu\le230$, and the odd sector is stable throughout the window.
\item \emph{Contour rings.} Let $\Gamma$ be the circle of radius 200 about $z_\Gamma\approx1555.18\,i$; its disc lies in $\{|\Re z|\le200\}$, inside the half-plane $\Re z<230$. On each of 290 complex neighbourhoods (polydiscs) of points of the window, a ring certificate proves that no even eigenvalue lies on $\Gamma$; with a shifted cell at the ring's centre and one node enclosure, $\Gamma$ then encloses exactly one even eigenvalue $\lambda_\Gamma(p)$. Hence $\lambda_\Gamma$ is a well-defined eigenvalue, algebraically simple in the even sector, that depends holomorphically on $p=(\alpha,\Rey)$.
\item \emph{Interpolation cells.} On 330 rectangles that tile $\W\setminus\Notch$, certified enclosures of $\lambda_\Gamma$ at Chebyshev nodes, combined with the holomorphy, bound $\lambda_\Gamma$ on the whole rectangle and prove $\Re\lambda_\Gamma>0$ there. Together with the shifted cells, this makes every point of $\W\setminus\Notch$ stable.
\end{enumerate}

\begin{figure}[!ht]
\centering
\begin{tikzpicture}[x=0.068\textwidth,y=1cm,font=\small,
                    lab/.style={right,align=left,inner sep=1pt},
                    arr/.style={->,shorten >=1pt}]
  \def\rc{1.2}\def\kk{0.311}
  \fill[gray!25] plot[domain=-3:3,samples=60] (\x,{\rc+\kk*\x*\x}) -- (3,4) -- (-3,4) -- cycle;
  \fill[gray!60] (-0.1,0) rectangle (0.1,4);
  \draw[dashed] (-4,4) -- (-4,0) -- (4,0) -- (4,4);
  \draw[thick] (-4,4) -- (4,4);
  \draw[thick] plot[domain=-3:3,samples=60] (\x,{\rc+\kk*\x*\x});
  \draw[densely dotted] (-4,\rc) -- (4,\rc);
  \foreach \a in {-4,0,4} \foreach \r in {0,4} \draw[fill=white] (\a,\r) circle (2.5pt);
  \fill (0,4) circle (2.5pt);
  \fill (0,\rc) circle (2pt);
  \node[below] at (-4,-0.05) {$\aN-w$};
  \node[below] at (0,-0.05) {$\aN$};
  \node[below] at (4,-0.05) {$\aN+w$};
  \node[below] at (0,-0.55) {$\alpha$};
  \node[left] at (-4.05,0) {$\Rey_{\rm low}$};
  \node[left] at (-4.05,\rc) {$\Rey_c$};
  \node[left] at (-4.05,4) {$\Rh$};
  \node[align=center] at (-1.7,3.3) {unstable\\$\Re\lambda_\Gamma\le0$};
  \node[align=center] at (-2.6,0.6) {stable\\$\Re\lambda_\Gamma>0$};
  \node at (2.6,0.4) {stable};
  \draw[arr] (4.6,4.45) node[lab]{$(\aN,\Rh)$: $\Re\lambda_\Gamma<0$\\(part~(2))} -- (0.12,4.08);
  \draw[arr] (4.6,3.15) node[lab]{neutral curve\\$\Re\lambda_\Gamma=0$} -- (2.55,3.15);
  \draw[arr] (4.6,2.0) node[lab]{$|\alpha-\aN|\le\delta$\\(part~(5))} -- (0.12,2.0);
  \draw[arr] (4.6,0.95) node[lab]{$(\alpha_c,\Rey_c)$: $\lambda_\Gamma=i\omega_c$\\(parts~(3), (4))} -- (0.12,1.18);
\end{tikzpicture}
\caption{The notch and parts (2)--(5) of Theorem~\ref{thm:main}, schematically and not to scale. The notch is open
at the sides and the bottom (dashed) and closed at the top. On its closure, dashed edges included, every eigenvalue other than
$\lambda_\Gamma$ has $\Re\mu>0$, so the unstable points are those on or above the neutral curve
$\Re\lambda_\Gamma=0$ (shaded). Circles: the six nodes of the notch cell, at schematic positions; the filled node at
$(\aN,\Rh)$ has $\Re\lambda_\Gamma<0$. The lowest unstable point is the critical point $(\alpha_c,\Rey_c)$; it lies in
the strip $|\alpha-\aN|\le\delta$ (dark), with $\delta\le5.58\cdot10^{-18}$. Outside the notch, every point with
$\Rey\le\Rh$ is stable (part~(1)).}
\label{fig:notch}
\end{figure}
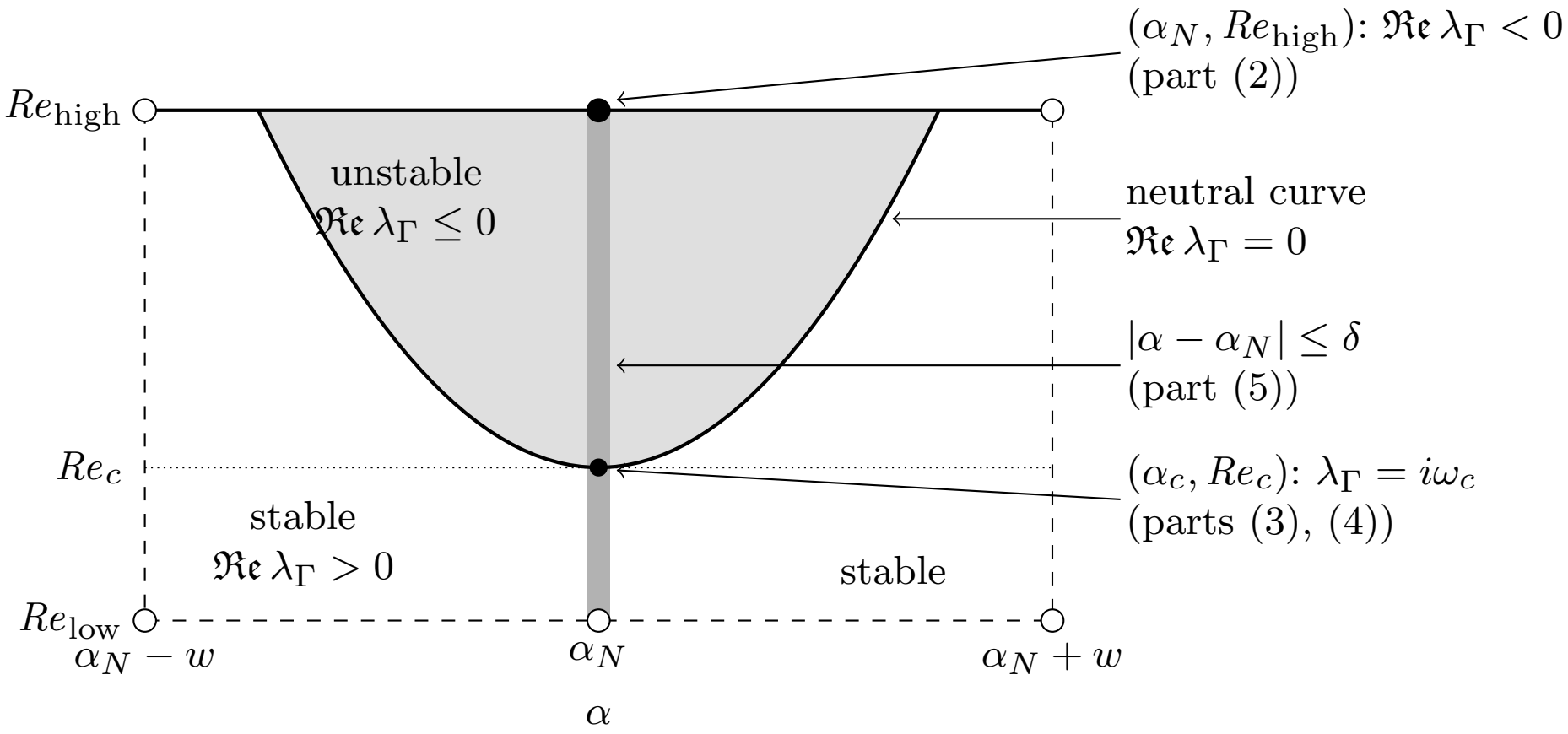

\paragraph{The notch and parts (2)--(4)} The closure $\overline\Notch$ of the notch lies inside the polydisc of one ring, so $\lambda_\Gamma$ is defined and continuous on it, and on $\overline\Notch$ every other eigenvalue has $\Re\mu>0$ (the other even ones $\Re\mu>230$). One further interpolation cell covers the notch and encloses
$\Im\lambda_\Gamma$ on it, and one of its nodes sits exactly at $(\aN,\Rh)$, where the enclosure of $\lambda_\Gamma$
has negative real part. This gives part~(2). The unstable points with $\Rey\le\Rh$ are then the points of the closed
notch where $\Re\lambda_\Gamma\le0$: a closed, nonempty subset of a compact set, so $\Rey$ attains its minimum, which
is part~(3). At a minimiser, $\Re\lambda_\Gamma<0$ would, by continuity, give an unstable point with smaller $\Rey$;
so $\lambda_\Gamma=i\omega_c$ is the only eigenvalue with $\Re\mu\le0$, and the enclosure of $\Im\lambda_\Gamma$ gives
$\omega_c>0$ and the bounds on $c_{r,c}$. This is part~(4). The same cell bounds the second $\alpha$-derivative of
$\Re\lambda_\Gamma$ from below on the notch; since $\Re\lambda_\Gamma\ge0$ along the critical segment, strict
convexity allows only one critical wavenumber, and a first-derivative bound locates it (parts~(5) and~(6)).
Figure~\ref{fig:notch} shows these elements schematically.

\paragraph{How the computation is organised} Every piece except the analytic ends rests on a certificate: a file
written by an untrusted generator, which records the choices that define the claim (trial functions are left to the
checker's helpers). A trusted checker reads each certificate, rebuilds every matrix it needs in ball arithmetic, and
decides each inequality, writing a decision file. A trusted assembler then reads the plans and the decision files,
binds each accepted record to the plan, runs the coverage tests in exact rational arithmetic, and prints the theorem
only if every check passes. Section~\ref{sec:computation} describes this in detail. In the run of record there are
2613 bulk certificates, 22 for the shifted cells, and the window certificates (one hub certificate, which bounds the lowest singular values at one point of the window and whose bound the interpolation cells import, 290 rings, and 331 interpolation
cells including the notch), 622 in all.

\section{The analytic ends}\label{sec:ends}

The region to be certified is $\{\alpha>0,\ 0<\Rey\le\Rh\}$. Its middle section is covered by finitely many certified pieces (energy columns and cells), checked by an exact coverage test on a finite interval $x_L\le x\le x_R$, where $x=\alpha^2$. However, the two ends cannot be handled that way. Every piece covers $x$ only to the right of its left edge, so
something must also cover $0<x\le x_L$; and an energy column has a fixed height in $a=\alpha\Rey$, while the top of the region, $a=\alpha\Rh$, grows without bound as $\alpha\to\infty$. We therefore treat both ends in closed form by the
energy method with explicit Poincar\'e constants.

\paragraph{The energy identity} With the notation of Section~\ref{sec:setting}, for $u\in H_0^2(-1,1)$ write
\begin{gather*}
  \eta_2=\|u''\|^2,\hspace{1.5em} \eta_1=\|u'\|^2,\hspace{1.5em} \eta_0=\|u\|^2,\\
  \beta(u)=\langle\tilde\Delta u,u\rangle=\eta_1+\alpha^2\eta_0,\hspace{1.5em} J(u)=\int_{-1}^1V'u'\bar u\,dy .
\end{gather*}
One integration by parts gives the formula for $\beta$, which is real and proportional to the kinetic energy of the
mode. For $u\neq0$, $\beta(u)\ge\eta_1>0$, since $u'\equiv0$ and $u(\pm1)=0$ force $u=0$. Expanding, and using
$\langle u'',u\rangle=-\eta_1$, gives $\|\tilde\Delta u\|^2=\eta_2+2\alpha^2\eta_1+\alpha^4\eta_0$, which is proportional to the
enstrophy. If
$Tu=\mu\tilde\Delta u$, $u\in\mathcal D\setminus\{0\}$, taking the inner product with $u$ and the real part yields
\begin{equation}\label{eq:energy}
  \Re\mu\;\beta(u)=\|\tilde\Delta u\|^2-\alpha\Rey\,\Im J(u).
\end{equation}
Indeed $\langle\tilde\Delta^2u,u\rangle=\|\tilde\Delta u\|^2$ for clamped $u$, and
$\langle(V\tilde\Delta+V'')u,u\rangle=\int V(|u'|^2+\alpha^2|u|^2)+J(u)-2\eta_0$, in which every term except $J$ is real; so
the real part of $i\alpha\Rey\langle(V\tilde\Delta+V'')u,u\rangle$ is $-\alpha\Rey\Im J(u)$. After division by
$-\Rey$, \eqref{eq:energy} is the Reynolds--Orr balance: the rate of change of energy equals production by shear
minus viscous dissipation. Since $\beta(u)>0$, the sign of $\Re\mu$ is the sign of the right side.

\begin{lemma}\label{lem:apriori}
For $u\in H_0^2(-1,1)$:
\begin{enumerate}
\item[(i)] $\eta_1\ge\frac{\pi^2}{4}\,\eta_0$;
\item[(ii)] $\eta_2\ge\pi^2\eta_1$;
\item[(iii)] $|\Im J(u)|\le2\sqrt{\eta_1\eta_0}\le\beta(u)/\alpha$ for every $\alpha>0$.
\end{enumerate}
\end{lemma}

\begin{proof}
(i) is the Poincar\'e inequality for $u\in H_0^1$ on an interval of length 2, with the Dirichlet constant $(\pi/2)^2$. (ii) The function $v=u'$ lies in $H_0^1$ and has zero mean, since $u(\pm1)=0$. Under these two constraints, a minimiser $v$ of $\|v'\|^2/\|v\|^2$, with minimum value $\lambda$, satisfies
$-v''=\lambda v+c_0$ for a constant $c_0$. If $c_0=0$, $v$ is a Dirichlet eigenfunction with mean zero, so $v=\sin(j\pi(y+1))$ and $\lambda=j^2\pi^2\ge\pi^2$. If $c_0\neq0$, the
boundary and mean conditions force $\tan\sqrt\lambda=\sqrt\lambda$, so $\sqrt\lambda>4.49$ and $\lambda>\pi^2$.
(iii) Since $V'=-2y$ and $|y|\le1$, $|\Im J|\le2\int|u'||u|\le2\sqrt{\eta_1\eta_0}$ by Cauchy--Schwarz, and
$2\alpha\sqrt{\eta_1\eta_0}\le\eta_1+\alpha^2\eta_0=\beta$.
\end{proof}

\begin{prop}\label{prop:ReE}
Let $\alpha>0$ and put $\alpha_\times=\pi\sqrt{(1+\sqrt5)/4}\approx2.826$ and
\[
  \Rey_E(\alpha)=
  \begin{cases}
    \dfrac{\pi}{4\alpha}\Big(\pi^2+2\alpha^2+\dfrac{4\alpha^4}{\pi^2}\Big), & \alpha\le\alpha_\times,\\[2ex]
    \alpha\sqrt{\pi^2+2\alpha^2}, & \alpha\ge\alpha_\times .
  \end{cases}
\]
If $0<\Rey<\Rey_E(\alpha)$, then every eigenvalue at $(\alpha,\Rey)$ has $\Re\mu>0$.
\end{prop}

\begin{proof}
Let $u$ be an eigenfunction. By \eqref{eq:energy}, (ii) and (iii),
\[
  \Re\mu\,\beta(u)\ \ge\ (\pi^2+2\alpha^2)\,\eta_1+\alpha^4\eta_0-2\alpha\Rey\sqrt{\eta_1\eta_0}.
\]
Put $t=\eta_0/\eta_1$, which lies in $(0,4/\pi^2]$ by (i). The right side is $2\alpha\sqrt t\,\eta_1\,\big(g(t)-\Rey\big)$, with
\[
  g(t)=\frac{\pi^2+2\alpha^2+\alpha^4t}{2\alpha\sqrt t}.
\]
Therefore, $\Re\mu>0$ whenever $\Rey<g(t)$ for every $t\in (0,4/\pi^2]$, that is, whenever $\Rey$ is less than the minimum of $g$ on that interval. The function $g$ decreases up to $t^*=(\pi^2+2\alpha^2)/\alpha^4$ and increases beyond there. If $t^*\ge4/\pi^2$, which is equivalent to $4\alpha^4-2\pi^2\alpha^2-\pi^4\le0$, that is
$\alpha\le\alpha_\times$, the minimum is $g(4/\pi^2)$, the first formula. Otherwise it is $g(t^*)=\alpha\sqrt{\pi^2+2\alpha^2}$.
\end{proof}

$\Rey_E$ is a lower bound for the energy-stability Reynolds number~\cite{Joseph1976}. It grows like $\pi^3/(4\alpha)$ as $\alpha\to0$ and like $\sqrt2\,\alpha^2$ as $\alpha\to\infty$. Thus, for sufficiently small or large $\alpha$ it exceeds $\Rh$.

\begin{cor}\label{cor:ends}
Let $\pi_{\rm lo}=3.14159265358979$ and $\pi_{\rm hi}=3.14159265358980$. If $x_L,x_R>0$ satisfy
\begin{equation}\label{eq:ends}
\begin{gathered}
  16\,x_L\Rh^2<\pi_{\rm lo}^6,\hspace{1.5em} x_L\le\pi_{\rm lo}^2\,\frac{1+2.236}{4},\\
  \Rh^2<x_R\,(\pi_{\rm lo}^2+2x_R),\hspace{1.5em} x_R\ge\pi_{\rm hi}^2\,\frac{1+2.2361}{4},
\end{gathered}
\end{equation}
then every $(\alpha,\Rey)$ with $\alpha^2\le x_L$ or $\alpha^2\ge x_R$, and $0<\Rey\le\Rh$, is stable.
\end{cor}

\begin{proof}
Since $2.236<\sqrt5<2.2361$ and $\pi_{\rm lo}<\pi<\pi_{\rm hi}$, the second and fourth inequalities give
$x_L\le\alpha_\times^2\le x_R$. \emph{Left end.} For $\alpha^2\le x_L$, the first formula applies, and dropping its
positive $\alpha$-terms gives $\Rey_E(\alpha)\ge\pi^3/(4\alpha)\ge\pi^3/(4\sqrt{x_L})>\Rh$, by the first inequality.
\emph{Right end.} For $\alpha^2\ge x_R$, the second formula applies; it is increasing in $\alpha$, so
$\Rey_E(\alpha)^2\ge x_R(\pi^2+2x_R)>x_R(\pi_{\rm lo}^2+2x_R)>\Rh^2$, by the third. In both cases
Proposition~\ref{prop:ReE} applies.
\end{proof}

\paragraph{The certified instance} The plan uses the dyadic end points
\begin{gather*}
  x_L=4256209314745382\cdot2^{-71}\approx1.80257\cdot10^{-6},\\
  x_R=4486024621195280\cdot2^{-40}\approx4080.016,
\end{gather*}
that is $\alpha_L\approx1.3426\cdot10^{-3}$ and $\alpha_R\approx63.875$. Using exact rational arithmetic, the assembler decides each of the four inequalities
\eqref{eq:ends} at these values. The first and third are the binding ones; they require
$x_L<\pi_{\rm lo}^6/(16\Rh^2)\approx1.80340\cdot10^{-6}$ and $x_R>4079.11$. The two inequalities involving $\sqrt5$ hold with a wide margin, since $\alpha_L\ll\alpha_\times\ll\alpha_R$, but they are needed for the corollary as stated. Neither end involves any eigenvalue computation.

\section{Energy columns}\label{sec:ecol}

Let $H_s=H_0^2(-1,1)\cap\{\text{parity }s\}$, $s\in\{e,o\}$, be the clamped space of parity $s$. Since $V$ is even,
parity commutes with $T$ and $\tilde{\Delta}$, so every eigenspace contains an eigenfunction of definite parity, and
the two sectors can be treated separately. An eigenfunction of definite parity lies in $\mathcal D\cap H_s$.

Unlike the analytic ends, which use the crude bounds of Lemma~\ref{lem:apriori}, an energy column uses the right
side of \eqref{eq:energy} itself. We define
\begin{equation}\label{eq:Q}
  Q_{x,a}(u) = \|\tilde{\Delta} u\|^2 - a\,\Im J(u),
\end{equation}
with $J$ as in Section~\ref{sec:ends}. Here $x=\alpha^2$ and $a=\alpha\Rey$: $Q$ depends on $\alpha$ only through
$\tilde{\Delta}$, hence through $x$, and on $\Rey$ only through $a$. We call
$(x,a)$ \emph{$Q$-positive} if $Q_{x,a}(u)>0$ for all nonzero $u\in H_s$. Then, if $u_\mu\in H_s\setminus\{0\}$ is
an eigenfunction for $\mu$, the energy identity \eqref{eq:energy} with $a=\alpha\Rey$ gives
\[
  \Re\mu\,\beta(u_\mu) = Q_{x,a}(u_\mu) > 0
  \quad\Longrightarrow\quad \Re\mu > 0 ,
\]
since $\beta(u_\mu)>0$.

For fixed $u$, $Q$ is affine in $a$ at fixed $x$ and increasing in $x$ at
fixed $a$. Together these show that if one corner, $(x_0,a_e)$, is $Q$-positive, so is a
half-infinite column. Note that in $(\alpha,\Rey)$, a column is the region under $\Rey = a_e/\alpha$,
$\alpha \geq \alpha_0$ (with $\alpha_0=\sqrt{x_0}$).

\begin{prop}\label{prop:column}
If $(x_0,a_e)$, with $x_0 > 0$ and $a_e>0$, is $Q$-positive, then every point of
$[x_0,\infty)\times[0,a_e]$ is $Q$-positive.
\end{prop}

\begin{proof}
Fix a nonzero $u\in H_s$ and $x\ge x_0$. The argument is pointwise in $u$.

\emph{Top edge.} Let $d = x - x_0 \ge 0$ and $\tilde{\Delta}_0 = -D^2 + x_0$,
so that $\tilde{\Delta} = \tilde{\Delta}_0 + d$. Since $d$ is real and
$\langle\tilde{\Delta}_0 u,u\rangle = \beta_0(u) = \|u'\|^2 + x_0\|u\|^2$
is real,
\[
  \|\tilde{\Delta} u\|^2
  = \|\tilde{\Delta}_0 u\|^2 + 2d\,\beta_0(u) + d^2\|u\|^2 .
\]
The production term in \eqref{eq:Q} does not depend on $x$, so for every $a$
\begin{equation}\label{eq:xmono}
  Q_{x,a}(u) - Q_{x_0,a}(u) = 2d\,\beta_0(u) + d^2\|u\|^2 \;\ge\; 0 .
\end{equation}
In particular $Q_{x,a_e}(u) \ge Q_{x_0,a_e}(u) > 0$.

\emph{Bottom edge.} At $a=0$, $Q_{x,0}(u) = \|\tilde{\Delta} u\|^2$. This is
positive because $\langle\tilde{\Delta} u,u\rangle = \beta(u) > 0$, so $\tilde{\Delta}u\neq0$.

\emph{Interior.} For $a\in[0,a_e]$ put $s=a/a_e\in[0,1]$. Since $Q$ is
affine in $a$,
\[
  Q_{x,a}(u) = (1-s)\,Q_{x,0}(u) + s\,Q_{x,a_e}(u) > 0 .
\]
As $u$ was arbitrary, $(x,a)$ is $Q$-positive.
\end{proof}

\begin{cor}\label{cor:column}
Under the hypotheses of Proposition~\ref{prop:column}, every $(\alpha,\Rey)$ with $\alpha\ge\alpha_0$ and
$0\le\Rey\le a_e/\alpha$ is stable in sector $s$: every eigenvalue with an eigenfunction in $H_s$ has $\Re\mu>0$.
\end{cor}

\begin{proof}
Such a point has $x=\alpha^2\ge x_0$ and $a=\alpha\Rey\in[0,a_e]$, so it is $Q$-positive by
Proposition~\ref{prop:column}, and the display before the proposition gives $\Re\mu>0$.
\end{proof}

\emph{What is certified.} $Q$-positivity of the corner cannot be checked function by function. Instead, the code
certifies a lower bound $\ell_1>0$ on the lowest eigenvalue $\lambda_1^E$ of the problem
$Q_{x_0,a_e}(u)=\lambda\,\beta_0(u)$ on $H_s$. By the min-max principle, $Q_{x_0,a_e}(u)\ge\lambda_1^E\beta_0(u)\ge
\ell_1\beta_0(u)>0$ for every nonzero $u$, which is the hypothesis of Proposition~\ref{prop:column}.

\subsection{Certifying an energy column}

Proposition~\ref{prop:column} leaves one quantity to certify for each column, a lower bound $\ell_1>0$ on $\lambda_1^E$, the lowest eigenvalue of $Q_{x_0,a_e}(u)=\lambda\,\beta_0(u)$ on $H_s$. Upper bounds on eigenvalues are easy to obtain (Rayleigh--Ritz); lower bounds are not. We obtain them by the Lehmann--Goerisch method~\cite{Lehmann1963,BehnkeGoerisch1994}, in the version given by Lahmann and Plum~\cite[Thm~4.1]{LP} (an abstract result, stated there in the setting of the Blasius problem and extracted from~\cite[Thm~2.4]{ZimmermannMertins1995}), combined with a homotopy that starts at a problem with known eigenvalues.

\paragraph{The buckling problem homotopy} For $R$ a constant chosen by the generator, with $t\in[0,1]$ we set
\[
  M_t(u)=\|\tilde\Delta_0u\|^2-(1-t)R\,\beta_0(u)-t\,a_e\Im J(u),\qquad N(u)=\beta_0(u).
\]
Let $\kappa_1(t)\le\kappa_2(t)\le\dots$ be the eigenvalues of
$M_t=\kappa N$ on $H_s$. At $t=1$ this is the target problem for $\lambda^E$. At $t=0$ it is the clamped-beam buckling problem, with explicit eigenvalues: $\kappa_j(0)=k_j^2+x_0-R$, where $k_j$ is the $j$-th positive root of
\[
  k\tan k=-\alpha_0\tanh\alpha_0\quad\text{(even)},\qquad \frac{\tan k}{k}=\frac{\tanh\alpha_0}{\alpha_0}\quad\text{(odd)}.
\]
The even equation has exactly one root in each interval $((j-\tfrac12)\pi,j\pi)$, and the odd equation exactly one root in each interval $(j\pi,j\pi+\tfrac{\pi}{2})$, $j=1,2,\dots$, and neither has other positive roots. If
$R\ge0$ and $R^2x_0\ge a_e^2$, then, since $|\Im J(u)|\le\beta_0(u)/\alpha_0$ (Lemma~\ref{lem:apriori}(iii)),
\[ \frac{dM_t}{dt}=R\beta_0-a_e\Im J\ \ge\ \Big(R-\frac{a_e}{\alpha_0}\Big)\beta_0\ \ge\ 0, \]
the last step being $R\ge a_e/\alpha_0$, i.e.\ $R^2x_0\ge a_e^2$; so each $\kappa_j(t)$ is nondecreasing in $t$. A lower bound established at some $t'$ therefore remains a lower bound for all $t\ge t'$.

\paragraph{One Lehmann--Goerisch step} Rayleigh--Ritz with $n$ trial functions $v_1,\dots,v_n$ provides upper bounds on
$\kappa_1(t),\dots,\kappa_n(t)$. The Lehmann--Goerisch theorem converts these into lower bounds, provided a number $\rho$, the \emph{Lehmann parameter},
is known with $\rho\le\kappa_{n+1}(t)$. This requires a Goerisch space: a Hilbert space $X_G$ and a map $T_G$ with $b_G(T_Gu,T_Gu)=M_t(u)+\varsigma N(u)$, where the shift $\varsigma\ge0$ makes the left side positive definite. Here $T_Gu=(\tilde\Delta_0u,(u',u))$ and
\[
  b_G\big((g,\xi),(g,\xi)\big)=\|g\|^2+\int_{-1}^1\xi^H W(y)\,\xi\,dy,\qquad
  W(y)=\begin{pmatrix}s_W&i\,t a_e\,y\\-i\,t a_e\,y&\kappa_W\end{pmatrix},
\]
with $s_W$ and $\kappa_W$ determined by $t$, $R$, $\varsigma$ and $x_0$. The off-diagonal entries of $W$ reproduce the
production term; $b_G$ is an inner product when $W(y)\succ0$ on $[-1,1]$, which holds if $\kappa_W>0$ and
$s_W\kappa_W>(ta_e)^2$. Let $A_0$ and $A_1$ be the Gram matrices of $M_t+\varsigma N$ and $N$ on the $v_j$, $P=A_0-\rho_{\rm sh}A_1$, and $B$ a further
Hermitian matrix built from these and from the Goerisch representers. The step makes three positivity tests,
$\rho_{\rm sh}A_1-A_0\succ0$, $B\succ0$, and, for each $k$ recorded, $\theta_kB-P\succ0$ on a $k$-dimensional subspace, and then gives
$\kappa_{n+1-k}(t)\ge\rho_{\rm sh}-\rho_{\rm sh}/(1-\theta_k)-\varsigma$, with $\rho_{\rm sh}=\rho+\varsigma$ and $\theta_k<0$ taken from the certificate. The remaining hypotheses of the theorem hold here: the spectrum is
discrete, since $N$ is compact relative to $M_t+\varsigma N$ on $H_s$, and the trial functions are linearly independent,
by the first positivity test (see the technical record~\cite{proofrecord} for the details).

\paragraph{The chain} An energy certificate is a chain of these steps along $t$. Its bounds table begins with the buckling values at $t=0$. Each step names, as the source of its $\rho$, an entry already in the table, of index at most $n+1$, at a parameter $t'\le t$, with value no less than $\rho$; by monotonicity this gives $\rho\le\kappa_{n+1}(t)$. We call this the \emph{index rule}. The step's new lower bounds, rounded down to dyadic numbers, enter the table and can justify later steps. The chain ends at $t=1$ with a bound $\ell_1$ on $\kappa_1(1)=\lambda_1^E$.

\paragraph{What the checker decides} The generator, which is untrusted, picks $R$, the step parameters $t$, the
values for $\rho$, $\theta_k$ and the claimed bounds, and records them in a certificate file. The trusted checker reads only
the certificate and exact data. Working in a basis of Chebyshev polynomial combinations that satisfy the clamped conditions (the basis of Shen~\cite{Shen1995}, found independently in~\cite{AuthorNSCmethod}; see also~\cite{BernardiMaday1989}), in which every operator and inner product is an
exact polynomial operation, it rebuilds every Galerkin and Gram matrix in Arb ball arithmetic~\cite{Arb}, and it
decides, using Arb predicates:
\begin{itemize}
\item the monotonicity premise $R\ge0$, $R^2x_0\ge a_e^2$;
\item each base value, by bracketing the buckling root, checking the signs at the ends and bisecting 100 times;
\item at each step, the admissibility of $W$, the three positivity tests (by Cholesky factorisation), and the
rule that links $\rho$ to an earlier entry;
\item that every claimed bound is at most the certified one;
\item for each energy-column record (ECOL): that the chain it named passed, is an energy chain with the record's sector, $x_0$
and $a_e$, and ends with an entry for $j=1$ at $t=1$ exactly, with $\ell_1>0$.
\end{itemize}
Trial functions and auxiliary matrices are proposed by numerical helper routines and inserted as exact dyadic
numbers; every inequality is decided for the matrices actually inserted, so a poor or wrong helper result can only
make a step fail.

\paragraph{Use in the cover} The assembler ties every accepted ECOL record to the plan through exact equality of its
literals, stops (and prints no theorem) if any plan column has $x_0\le0$ or $a_e\le0$, and feeds $[x_0,\infty)\times[0,a_e]$ into the exact coverage
test of Section~\ref{sec:coverage}. The run of record uses 444 energy columns, 234 being even and 210 odd.

\begin{figure}
\includegraphics[width=\textwidth]{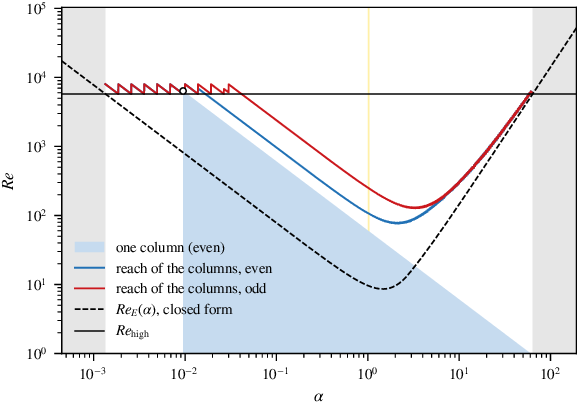}

  \caption{Coverage of the energy columns in $\Rey,\alpha$ space. For each sector, the solid curve is the largest $\Rey$ covered by the energy columns at each $\alpha$. The union of the columns is the region below it. Each column contributes a piece of a hyperbola $\Rey = a_e/\alpha$, so the curve jumps up at the corner of each new column. Shaded: a single even column, with corner $(\alpha_0, a_e) \approx (0.0095, 60.6)$ (circle), covering $\alpha \geq \alpha_0$ and $\Rey \leq a_e/\alpha$; at $\alpha_0$ it reaches $\Rey \approx 6370$. Dashed: the closed-form energy bound $\Rey_E(\alpha)$ of Proposition~\ref{prop:ReE}; points below it are stable without any computation. Horizontal line: $\Rh$. Grey: the analytic ends. Gold: the window's $\alpha$-range. Both axes are logarithmic.} \label{fig:ecols}
\end{figure}

Figure~\ref{fig:ecols} shows what the columns achieve. In the $(\alpha,\Rey)$ plane a column is not a rectangle but
the region under the hyperbola $\Rey=a_e/\alpha$ for $\alpha\ge\alpha_0$, so a column with a moderate $a_e$ at small
$\alpha_0$ reaches a large Reynolds number: the highlighted column, with $a_e\approx60.6$ at $\alpha_0\approx0.0095$,
reaches $\Rey\approx6370$ at its corner, above $\Rh$. This is the long-wave effect noted above: at fixed $a$ the
production term does not depend on $\alpha$, while the dissipation stays bounded below, so the energy limit in $a$
stays bounded away from zero and the limit in $\Rey$ grows like $1/\alpha$.

The certified columns lie far above the closed-form bound $\Rey_E(\alpha)$ of Proposition~\ref{prop:ReE}. That bound
uses only the Poincar\'e constants and the crude estimate $|\Im J|\le\beta/\alpha$, whereas each column is certified
for the actual form $Q$. Conversely, no column can reach beyond the true energy-stability limit, since a $Q$-positive
corner is energy stable. Where the reach of the columns exceeds $\Rh$, the columns alone cover the whole height of the
region; elsewhere the Lyapunov cells of Section~\ref{sec:cells} cover the part above them.

\section{Lyapunov cells}\label{sec:cells}

Above the energy columns the energy method is too weak: production by shear can outweigh dissipation for some perturbation, even though no eigenmode grows. To make further progress, we change the inner product in which energy is measured, so that the directions in which the energy can grow are weighted differently.
The idea goes back to Lyapunov: all eigenvalues of a matrix $A$ lie in the right half-plane if there is a positive definite $H$ with $HA+A^HH\succ0$. Here $H$ is the identity plus a correction of finite rank.

\paragraph{The modified form} Let $\varphi_1,\dots,\varphi_r\in H_s$ be fixed, linearly independent functions (in practice these are computed numerically by the generator, but any choice is admissible), and let $k$ be a Hermitian
$r\times r$ matrix. For $u\in H_s$ put $x_j(u)=\beta(u,\varphi_j)$, where $\beta(u,v)=\langle\tilde\Delta u,v\rangle$,
and
\[
  Gu=u+\sum_{i,j}k_{ij}\,x_j(u)\,\varphi_i,\qquad
  h(u)=\beta(Gu,u)=\beta(u)+x(u)^Hk\,x(u),
\]
which is real. For a shift $\sigma\in\mathbb R$ we define
\begin{equation}\label{eq:Fsigma}
  F^\sigma(u)=\Re\big\langle(T-\sigma\tilde\Delta)u,\ Gu\big\rangle .
\end{equation}
With $k=0$ and $\sigma=0$, $G$ is the identity and $F^0=Q_{x,a}$ is the energy form. Let $\Phi\succ0$ be the $\beta$-Gram matrix of the
$\varphi_j$ and $S=\Phi+\Phi k\Phi$. Writing $u=\sum c_j\varphi_j+u_\perp$ with $u_\perp$
$\beta$-orthogonal to the $\varphi_j$ gives
\begin{equation}\label{eq:hdecomp}
  h(u)=\beta(u_\perp)+c^HSc ,
\end{equation}
so $h$ is negative in no more than $\nu_-(S)$ directions, where $\nu_-(S)$ is the number of negative eigenvalues of $S$.

\begin{lemma}[Lyapunov inertia lemma]\label{lem:inertia}
Let $\alpha>0$, $a\ge0$, $\sigma\in\mathbb R$, and $\kappa\ge\nu_-(S)$. If $F^\sigma(u)>0$ for every nonzero
$u\in\mathcal D\cap H_s$, then the eigenvalues of sector $s$ with $\Re\mu\le\sigma$, counted with algebraic multiplicity, number
at most $\kappa$, and none has $\Re\mu=\sigma$. In particular, if $\sigma=0$ and $\kappa=0$, every eigenvalue of
sector $s$ has $\Re\mu>0$.
\end{lemma}

\begin{proof}
For an eigenpair, $\langle(T-\sigma\tilde\Delta)v,Gv\rangle=(\mu-\sigma)\langle\tilde\Delta v,Gv\rangle=(\mu-\sigma)h(v)$,
so $(\Re\mu-\sigma)\,h(v)=F^\sigma(v)>0$. To count with multiplicity, let $M$ be the sum of the generalised
eigenspaces in $H_s$ of the eigenvalues with $\Re\mu\le\sigma$. These eigenvalues lie in a bounded set: $\Re\mu$ is
bounded below by \eqref{eq:energy} and Lemma~\ref{lem:apriori}, and the imaginary part of $\langle Tu,u\rangle=
\mu\beta(u)$ gives $\Im\mu\,\beta(u)=\alpha\Rey\,\Re\langle Pu,u\rangle$, which is bounded by a multiple of
$\alpha\Rey\,\beta(u)$. So there are finitely many, and $M$ is finite-dimensional and invariant under
$\cL$. For $v\in M$, $h(\cL v,v)=\langle Tv,Gv\rangle$, so the operator $A=(\cL-\sigma)|_M$ satisfies
$\Re h(Av,v)=F^\sigma(v)>0$ for $v\neq0$. In a basis of $M$, with $H$ the Gram matrix of $h$, this says
$C:=HA+A^HH\succ0$. If $Ac=\lambda c$, then $2\Re\lambda\;c^HHc=c^HCc>0$, so $\Re\lambda\neq0$; since the eigenvalues
of $A$ are $\mu-\sigma$ with $\Re\mu\le\sigma$, all have $\Re\lambda<0$. Then
$-H=\int_0^\infty e^{A^Ht}Ce^{At}\,dt\succ0$, so $h$ is negative definite on $M$. By \eqref{eq:hdecomp}, $h\ge0$ on a
subspace of $H_s$ of codimension at most $\nu_-(S)\le\kappa$, which meets $M$ only in $0$; hence $\dim M\le\kappa$.
\end{proof}

Two kinds of certificate use this lemma. A \emph{plain} cell has $\sigma=0$ and $\kappa=0$, and proves stability.
A \emph{shifted} cell has $\sigma=230$, and $\kappa=1$ in the even sector or $\kappa=0$ in the odd sector; the shifted
cells are used in the window (Section~\ref{sec:window}).

\paragraph{From points to rectangles} A cell is a rectangle $[\alpha_0,\alpha_3]\times[a_1,a_2]$ in $(\alpha,a)$,
with $x_0=\alpha_0^2$ and $D=\alpha_3^2-\alpha_0^2>0$. The data $(\varphi,k)$ are fixed over the cell, and all
quantities are measured in the frame of $\alpha_0$: $\beta_0$ and the functionals at $\alpha_0$. Two exact facts make a
finite check possible.
\begin{itemize}
\item \emph{Affine in $a$.} $T$ is affine in $a$, and $G$ does not depend on $a$, so $F^\sigma$ is affine in $a$.
\item \emph{Cubic in $x$.} With $d=x-x_0$, $\tilde\Delta=\tilde\Delta_0+d$, and every term of $F^\sigma$ expands
exactly: for fixed $u$,
\[
  F^\sigma_{x,a}(u)=p_0+p_1d+p_2d^2+p_3d^3,
\]
where the $p_m$ are explicit in $\|\tilde\Delta_0u\|^2$, $\beta_0(u)$, $\|u\|^2$, $\Im J(u)$ and finitely many inner
products of $u$ with fixed polynomials.
\end{itemize}

\begin{figure}
\includegraphics[width=\textwidth]{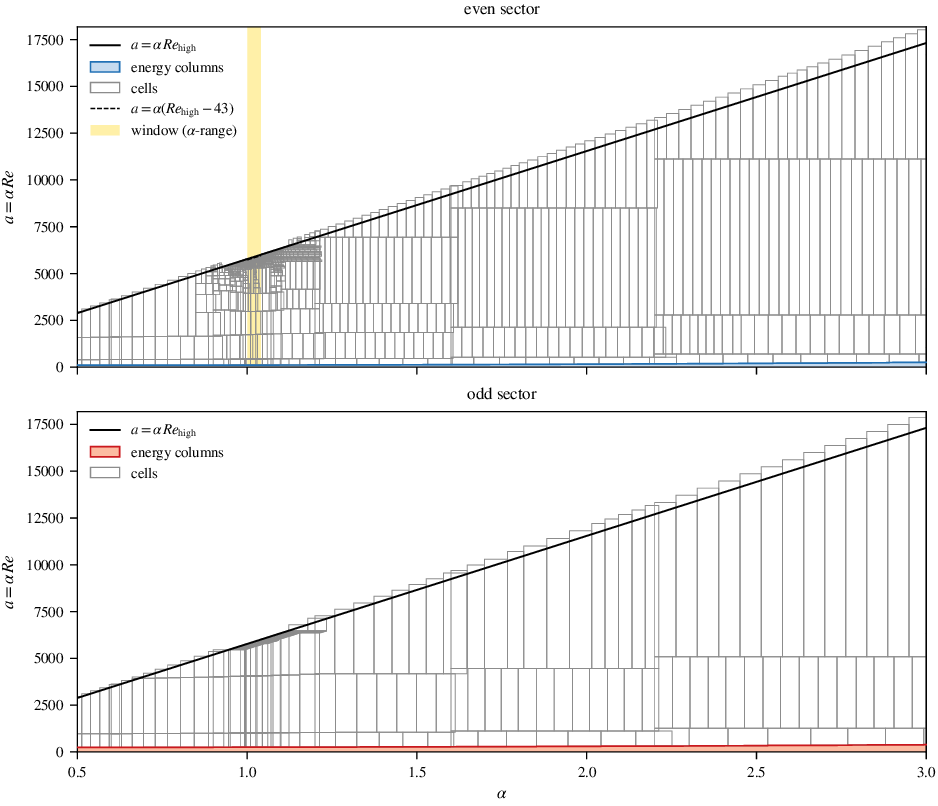}

  \caption{A zoom of the bulk cover for $0.5 \leq \alpha \leq 3$, even sector (top) and odd sector (bottom), on linear axes. Outlined rectangles: the Lyapunov cells, each certified by the bounds at its four corners (Lemma \ref{lem:cell}); 1826 (even) and 247 (odd) cells lie in this range, with widths in $\alpha$ from $2.494\times10^{-5}$ to 0.1267. Shaded: the energy columns, which cover the region below the cells. Cells may overlap each other and the columns, since the cover requires only that their union contain the region below $a = \alpha \Rh$ (solid line). In the even sector, over the window's $\alpha$-range (gold), the bulk cover is needed only up to $a = \alpha(\Rh - 43)$ (dashed); above it the window certificates take over.} \label{fig:cells}
\end{figure}

Figure~\ref{fig:cells} shows a part of the cover. The cells stand on the energy columns and stack up to the top of
the region, $a=\alpha\Rh$. Their shapes reflect the two limits in Lemma~\ref{lem:cell}: the width $D$ is limited by
the remainder $\tfrac14D^2C$, which grows with $a_2$ and with the size of the correction $k$, and the height by the
corner margins $\gamma\nu$, which shrink as $a$ approaches the limit of what a given $(\varphi,k)$ can certify.
The generator chooses each cell to be as large as these limits allow, independently of its neighbours, so cells
may overlap each other and the columns; the coverage test (Section~\ref{sec:coverage}) requires only that their union
contain the region. In the even sector, over the $\alpha$-range of the window, the cells are needed only up to
$a=\alpha(\Rh-43)$, where the window takes over.

\begin{lemma}[cells]\label{lem:cell}
Let the cell be $[x_0,x_0+D]\times[a_1,a_2]$ with $x_0>0$ and $0\le a_1\le a_2$. Suppose that at the four corners, with $j=1,2$,
$F^\sigma_{x_0,a_j}\ge\gamma_{0j}\,\nu\beta_0$ and $F^\sigma_{x_0+D,a_j}\ge\gamma_{3j}\,\nu\beta_0$ on $H_s$, with
$\nu>0$, and let $\gamma_{\min}$ be the least of the four $\gamma$'s. Suppose $\Phi_0\succ0$. Let $C$ be a bound with $p_2+(D+d)p_3\le
C\beta_0(u)$ for all $u$, all $d\in[0,D]$ and all $a\in[a_1,a_2]$. If
\[
  \delta:=\nu\gamma_{\min}-\tfrac14D^2C>0
\]
and $\nu_-(S)\le\kappa$ at $\alpha_3$, then at every point of the cell $F^\sigma\ge\delta\beta_0>0$ on $H_s$ and
$\nu_-(S)\le\kappa$, so the conclusions of Lemma~\ref{lem:inertia} hold at every point of the cell.
\end{lemma}

\begin{proof}
By affinity in $a$ it suffices to take $a=a_1$ or $a=a_2$. For the cubic $p(d)$,
\[
  p(d)=\Big(1-\frac dD\Big)p(0)+\frac dD\,p(D)-d(D-d)\big(p_2+(D+d)p_3\big),
\]
and $0\le d(D-d)\le D^2/4$ on $[0,D]$, so $p(d)\ge(\nu\gamma_{\min}-D^2C/4)\beta_0$. For the inertia,
$\Phi_d=\Phi_0+d\,\Gamma$ with $\Gamma$ the $L^2$ Gram matrix of the $\varphi_j$, so $\Phi_d$ increases with $d$; then
$S_d=\Phi_d(\Phi_d^{-1}+k)\Phi_d$ is congruent to $\Phi_d^{-1}+k$, which decreases with $d$, and its number of negative
eigenvalues is largest at $d=D$.
\end{proof}

The bound $C$ is given explicitly in terms of $1/(x_0+\pi^2/4)$, a norm of $k$, upper bounds on the largest eigenvalues of three Gram matrices of the $\varphi_j$, $a_2$, $D$ and $|\sigma|$. The remainder term $D^2C/4$ is what limits the width $D$ of a cell; the corner margins $\gamma\nu$ limit its height in $a$.

\paragraph{Certifying a corner} At each corner we require a lower bound for the form $F^\sigma$ relative to $\beta_0$, which is again a lower eigenvalue bound, now for a modified problem. In the frame of $\alpha_0$,
\[
  F^\sigma(u)=M_0(u)+z(u)^H\cK z(u),\qquad
  M_0(u)=\|\tilde\Delta_0u\|^2+c_\beta\beta_0(u)+c_0\|u\|^2-a\Im J(u),
\]
where $c_\beta$ and $c_0$ are constants, $z(u)$ is a vector of finitely many inner products of $u$ with fixed polynomials, and $\cK$ is a Hermitian matrix. The bound is obtained in two stages, each built from Lehmann--Goerisch steps as in Section~\ref{sec:ecol}.
\begin{enumerate}
\item \emph{Base.} $M_0$ differs from the energy form $Q$ only by multiples of $\beta_0$ and $\|u\|^2$, so lower bounds
for its eigenvalues follow from those of $Q$, which an energy chain at the same point provides.
\item \emph{Stage A.} Split $\cK=\cK_+-\cK_-$ with $\cK_+\succ0$ and $\cK_-\succeq0$ (a low-rank part plus a small
multiple of the identity). The family
$M_0+\tau\,z^H\cK_+z$, $0\le\tau\le1$, is nondecreasing in $\tau$, and a homotopy in $\tau$ carries the bounds from
$\tau=0$ to $\tau=1$.
\item \emph{Stage B.} The negative part is moved into the right-hand form: with $M=M_0+z^H\cK_+z$ and
$N=z^H\cK_-z+\nu\beta_0$, a bound $M\ge\gamma N$ with $\gamma\ge1$ gives $F^\sigma=M-z^H\cK_-z\ge\gamma\nu\beta_0$. On
the subspace of finite codimension where the low-rank part of $\cK_-$ vanishes on $z(u)$, $N$ is at most a certified
multiple of $\beta_0$, so the stage-A bounds give a lower bound for a higher eigenvalue of the pair $(M,N)$; one more
Lehmann--Goerisch step turns it into the bound $\gamma$ for the lowest.
\end{enumerate}

\paragraph{What the checker decides} Working in ball arithmetic, the checker verifies seven things for each cell. First, the four corner bounds
(the energy chains, the stage-A chains, and the stage-B steps, each by the rules of Section~\ref{sec:ecol}). Second, that the
four corner forms are the right ones, with the same data $(\varphi,k)$, sector, $\sigma$, $\nu$ and $D$. Third, that $\Phi_0\succ0$. Fourth, the three eigenvalue bounds entering $C$. Fifth, the value of $C$ and of the remainder. Sixth, the inertia at $\alpha_3$, by
positive definiteness of $S_D+YY^H$ for a recorded matrix $Y$ with $\kappa$ columns (none for a plain cell). Seventh, that
$\delta>0$. The exact expansion in $d$ is computed by the checker itself from the data. The functions $\varphi_j$ and
the matrix $k$ are recorded in the certificate as exact dyadic numbers; the proof
does not depend on how they were found.

\paragraph{Use in the cover} As with the columns, the assembler binds every accepted cell to the plan by exact equality of its literals (sector, $x_0$, $D$, $a_1$, $a_2$) and uses the rectangle $[x_0,x_0+D]\times[a_1,a_2]$ in the coverage test. The run of record uses 3026 plain cells in the bulk, together with 22 shifted cells, 11 in each sector, over the window.

\section{Assembling the bulk cover}\label{sec:coverage}

The previous sections give three kinds of certified piece: namely the analytic ends, the energy columns and the cells. In this section we show how they are combined, and what they prove together. Everything here is exact: each piece is a rectangle with dyadic corners, and the test is performed in rational arithmetic.

\paragraph{Which records count} The plan lists the pieces: for each column its sector, $x_0$ and $a_e$, and for each cell its sector, $x_0$, $D$, $a_1$ and $a_2$. A piece counts only if the decision file of its certificate meets all of the following conditions.
\begin{enumerate}
\item It was written by the declared build of the checker: it carries exactly one build line, whose source hash is the one declared for the run.
\item It names the certificate it decided, by that certificate's hash.
\item It records no failed decision, and ends with the checker's final pass line.
\item It echoes exactly one record of the piece's kind and number, whose literals are exactly those of the plan (equality of dyadic numbers), with the right shift and inertia: $\sigma=0$, $\kappa=0$ for the plain cells, and $\sigma=230$ with $\kappa=1$ (even) or $\kappa=0$ (odd) for the shifted cells.
\item It holds that record's own pass verdict.
\item The generator's log for the piece contains none of the messages that mark the invalid retry of the first proof or its relatives.
\end{enumerate}
Any piece that fails any of these tests is simply not used, and the coverage test of Lemma~\ref{lem:cov} then decides whether the pieces that remain are enough. Nothing else is needed from the plan: the rest of the claim is inside the certificate, and has been decided by the checker. The window's files (the hub, the rings, the interpolation cells and the notch) are accepted by the same rule, and must also carry the box decimals exactly, use only even-sector points, and contain no chain of the bulk's kind.

\paragraph{The region, sector by sector} For $x_L\le x\le x_R$ let
\[
  \mathcal R_s=\{(x,a):\ x_L\le x\le x_R,\ 0\le a\le\sqrt x\,\mathrm{Top}_s(x)\},
\]
where $\mathrm{Top}_s$ is a step function, constant between consecutive points of a finite set of breakpoints. In the
odd sector $\mathrm{Top}_o\equiv\Rh$. In the even sector $\mathrm{Top}_e=\Rh$, except over the window's range of
$\alpha$, $[\aN-A,\aN+A]$ with $A=w+1311\cdot2^{-16}\approx0.0200$, where $\mathrm{Top}_e=\Rh-43$. The part of the
region that the even bulk does not need to cover is the image of the window,
\[
  \W'=\{(x,a):\ (\aN-A)^2\le x\le(\aN+A)^2,\ \sqrt x\,(\Rh-43)\le a\le\sqrt x\,\Rh\}.
\]

\begin{lemma}[exact coverage test]\label{lem:cov}
Let $U_1<\dots<U_n$ be all the $x$-edges of the pieces of sector $s$, together with $x_L$, $x_R$ and the breakpoints
of $\mathrm{Top}_s$. On each interval $I=[U_k,U_{k+1}]$, let $c$ be the height reached by the following sweep: sort
the pieces whose $x$-range contains $I$ by their lower edge $a_1$; start from $c=0$, and for each piece in turn, if
$a_1\le c$, put $c=\max(c,a_2)$. Then $\mathcal R_s$ is covered by the pieces if and only if
\[
  c^2\ \ge\ U_{k+1}\,\mathrm{Top}_s^2\qquad\text{on every interval } I .
\]
\end{lemma}

\begin{proof}
In the $(x,a)$ plane every piece is a rectangle: a cell is $[x_0,x_0+D]\times[a_1,a_2]$ and a column is $[x_0,\infty)\times[0,a_e]$. As no edge lies in the interior of $I$, a piece either contains the whole of $I$ in its $x$-range or meets $I$ at most at an end point, and in the first case it covers $I\times[a_1,a_2]$. The sweep determines the largest $c$ such that $[0,c]$ is contained in the union of these $a$-intervals. On $I$, $\mathrm{Top}_s$ is constant, so the top of the region, $\sqrt x\,\mathrm{Top}_s$, is largest at the right end, $x=U_{k+1}$. So the region over $I$ is covered if and only if $c\ge\sqrt{U_{k+1}}\,\mathrm{Top}_s$. The square root is avoided by squaring both sides.
\end{proof}

Overlaps between pieces are permitted and have no adverse effect. Deciding at the right end is slightly conservative: the test may ask for more than the region requires near the left end of an interval, but never less.

\paragraph{The bulk cover} The coverage test is applied three times.
\begin{enumerate}
\item \emph{Odd sector.} The odd columns and plain cells, together with the 11 odd shifted cells, cover
$\mathcal R_o$ with $\mathrm{Top}_o\equiv\Rh$, window included. An odd shifted cell has $\sigma=230$ and $\kappa=0$,
so by Lemma~\ref{lem:inertia} no odd eigenvalue has $\Re\mu\le230$ there, which is more than stability.
\item \emph{Even sector, outside the window.} The even columns and plain cells cover $\mathcal R_e$ with
$\mathrm{Top}_e$ as above, that is, everything except $\W'$.
\item \emph{Even sector, the window.} The 11 even shifted cells cover $\W'$. This is checked on slabs: between
consecutive points of the set formed by the window's two edges and the edges of the even shifted cells inside it, the
cells spanning the slab $[u,v]$, swept from below, must start at or below the bottom of $\W'$ at the left end,
$a_1^2\le u(\Rh-43)^2$, and reach its top at the right end, $c^2\ge v\,\Rh^2$.
\end{enumerate}

\begin{prop}[the bulk]\label{prop:bulk}
Let $\alpha>0$ and $0<\Rey\le\Rh$.
\begin{enumerate}
\item[(a)] If $(\alpha,\Rey)$ is not in the window $\W$, it is stable.
\item[(b)] If $(\alpha,\Rey)\in\W$, every odd eigenvalue has $\Re\mu>0$, and at most one even eigenvalue,
counted with algebraic multiplicity, has $\Re\mu\le230$.
\end{enumerate}
\end{prop}

\begin{proof}
Put $x=\alpha^2$, $a=\alpha\Rey$, so $0<a\le\sqrt x\,\Rh$. If $x\le x_L$ or $x\ge x_R$, Corollary~\ref{cor:ends}
applies. Otherwise $(x,a)\in\mathcal R_o$, so it lies in an odd column or an odd cell, and no odd eigenvalue has
$\Re\mu\le0$ (Corollary~\ref{cor:column} and Lemmas~\ref{lem:inertia} and~\ref{lem:cell}). If $(\alpha,\Rey)\notin\W$,
then $(x,a)\notin\W'$, so it lies in an even column or an even plain cell, and no even eigenvalue has $\Re\mu\le0$.
Since every eigenvalue has an eigenfunction of definite parity, this proves (a). If $(\alpha,\Rey)\in\W$, then
$(x,a)\in\W'$ lies in an even shifted cell, which has $\sigma=230$ and $\kappa=1$; Lemma~\ref{lem:inertia} gives (b).
\end{proof}

In the run of record the coverage test succeeds in both sectors, with 444 columns, 3026 plain cells and 22 shifted cells. This leaves the even sector inside the window, where at most one eigenvalue can have $\Re\mu\le0$. In the next section we track that eigenvalue.

\section{The window}\label{sec:window}

In the window $\W=[\aN-A,\aN+A]\times[\Rh-43,\Rh]$ the odd sector is stable and, by
Proposition~\ref{prop:bulk}(b), at most one even eigenvalue has $\Re\mu\le230$. This section shows that this eigenvalue, the Tollmien--Schlichting eigenvalue, has positive real part everywhere in the window except in the notch $\Notch$, encloses it on the notch, and shows
that it has a single minimum point there. Throughout, $p=(\alpha,\Rey)$, everything is in the even sector, and points of the window are written on the lattice $\alpha=\aN+i\cdot2^{-56}$, $\Rey=\Rh+j\cdot2^{-76}$.

The plan is: isolate the eigenvalue inside a fixed circle $\Gamma$ in the $\mu$-plane, uniformly over complex neighbourhoods of the window, so that it becomes a holomorphic function $\lambda_\Gamma(p)$; enclose its values at finitely many points; and bound it everywhere by Chebyshev interpolation.

\paragraph{The contour} Let $\Gamma=\{|z-z_\Gamma|=200\}$ with $z_\Gamma=i\,y_g2^{-32}\approx1555.18\,i$, close to the Tollmien--Schlichting eigenvalue at $(\aN,\Rh)$. Its closed disc lies in $\{|\Re z|\le200\}$, inside the half-plane $\Re z<230$. So by Proposition~\ref{prop:bulk}(b), at every real point of the window at most one even eigenvalue lies inside $\Gamma$.

\begin{figure}[h!]
\includegraphics[width=\textwidth]{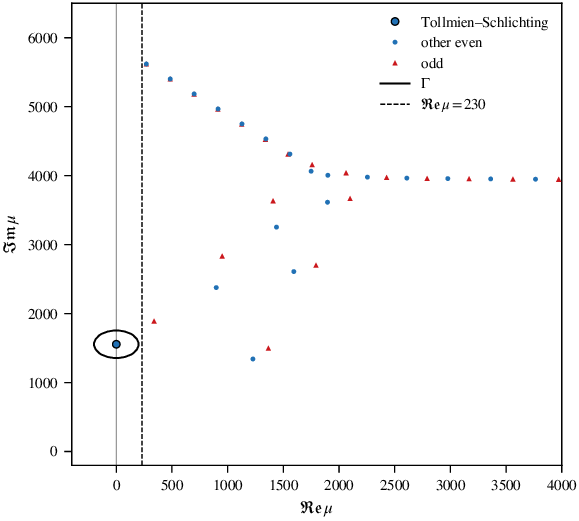}
  \caption{Numerical illustration of the even Orr--Sommerfeld eigenvalues at $(\aN,\Rh)$, computed by Chebyshev collocation in double precision (following~\cite[Program~40]{TrefethenSMM}). The Tollmien--Schlichting eigenvalue (large blue circle) lies on the imaginary axis; all other even (blue circles) and all odd (red triangles) eigenvalues lie to the right of $\Re \mu = 230$ (dashed). The contour $\Gamma$ of radius 200 about $z_\Gamma \approx 1555.18i$ encloses only the Tollmien--Schlichting eigenvalue, and its disc lies in $|\Re \mu| \leq 200 < 230$.} \label{fig:spectrum}
\end{figure}

Figure~\ref{fig:spectrum} shows the situation at $(\aN,\Rh)$, in an ordinary numerical computation that is not part of the proof. The Tollmien--Schlichting eigenvalue lies on the imaginary axis near $1555\,i$, and $\Gamma$ encloses it and nothing else. All the other eigenvalues, even and odd, lie to the right of the line $\Re\mu=230$; the nearest has $\Re\mu\approx 269$. This gap is what the proof uses. The shifted cells, with $\sigma=230$,
prove that at most one even eigenvalue has $\Re\mu\le230$ anywhere in the window, without locating the others. Because the disc of $\Gamma$ lies in $|\Re z|\le200$, that one eigenvalue cannot leave the disc of $\Gamma$ without first crossing $\Gamma$ itself, which the ring certificates exclude.

\subsection{Lower bounds for singular values}

The operator $T$ is not self-adjoint, so its eigenvalues have no min-max characterisation. Instead we work with
\begin{gather*}
  T(p,z)=T(p)-z\tilde\Delta,\\
  \nu_j(p,z)=\text{the $j$-th min-max value of }\frac{\|T(p,z)u\|^2}{\|\tilde\Delta u\|^2}\ \text{ on even }u\in\mathcal D,
\end{gather*}
the squared singular values of $T(p,z)$ relative to $\tilde\Delta$. These are eigenvalues of a self-adjoint problem,
and $z$ is an eigenvalue at $p$ exactly when $\nu_1(p,z)=0$. Lower bounds on $\nu_1$ and $\nu_2$ are obtained by a
second Lehmann--Goerisch family, again by a homotopy from a problem with known eigenvalues:
\[
  M_s(u)=s\,\|T(p,z)u\|^2+(1-s)\,C_1\|\tilde\Delta^2u\|^2+c_s\|\tilde\Delta u\|^2,\qquad N(u)=\|\tilde\Delta u\|^2,
\]
with $0<C_1<1$, $c_s=c_0+sc_2$, and $s=t^4$, $t\in[0,1]$. At $s=0$ this is the clamped-plate problem, whose eigenvalues
$C_1(k_j^2+\alpha^2)^2+c_0$ are given by explicit transcendental equations for $k_j$, bracketed and bisected as for the
buckling problem. The constant $c_2$ is chosen so that $M_s$ is nondecreasing in $s$, using $\|T u-\tilde\Delta^2u\|\le
M_c\|\tilde\Delta u\|$ for an explicit $M_c$. At $s=1$ the eigenvalues are $\nu_j+c_0+c_2$. Such a chain is called a
\emph{hub}. Two further facts move these bounds around:
\begin{itemize}
\item \emph{In $z$:} $\|(T(p,z)-T(p,z'))u\|=|z-z'|\,\|\tilde\Delta u\|$, so $\sqrt{\nu_j}$ changes by at most $|z-z'|$.
\item \emph{In $p$:} for $p$ near $p_0$, real or complex, $\|(T(p,z)-T(p_0,z))u\|\le\varepsilon\|\tilde\Delta_0u\|$ with an
explicit $\varepsilon$ built from moduli only (of the parameter differences, of $z$ and of $\alpha\Rey$).
\end{itemize}

\subsection{Node enclosures}

\begin{lemma}[node enclosure]\label{lem:node}
Let $\hat p$ be a real point of the window, $\hat\mu\in\mathbb C$ and $\omega$ an even polynomial satisfying the clamped
conditions. Suppose a certified lower bound on $\nu_2(\hat p,\hat\mu)$ is available. Then a computable radius
$\mathrm{rad}$, built from $\delta\ge\|T(\hat p,\hat\mu)\omega\|$ and that bound, has the following property: if the
computation succeeds, there is an even eigenvalue $\lambda$ at $\hat p$, algebraically simple as an eigenvalue of
the problem restricted to even functions, with
$|\lambda-\hat\mu|\le\mathrm{rad}$. If moreover $\mathrm{rad}<200$ and $(200-\mathrm{rad})^2>|\hat\mu-z_\Gamma|^2$, the
closed disc about $\hat\mu$ lies inside $\Gamma$.
\end{lemma}

\begin{proof}[Sketch]
The residual $\delta$ is an exact norm of a polynomial. From the bound on $\nu_2$ and the near-eigenvector $\omega$, a
constrained lower bound on $\|Tu\|^2/\|\tilde\Delta u\|^2$ over $u$ with $\langle u,\omega\rangle=0$ follows: if $\omega$
is close to the first singular vector, every $u$ orthogonal to $\omega$ is far from it. A bordered Lehmann--Goerisch
step turns this into a lower bound for the problem bordered by $\omega$, and an eigenvalue inclusion theorem of Lahmann and Plum~\cite[Thm~2.1]{LP}, applied with the functional
$u\mapsto\langle u,\omega\rangle$, gives the eigenvalue $\lambda$,
its simplicity and the radius. The full argument is in the technical record (Appendix~\ref{app:correspondence}).
\end{proof}

All the node enclosures of the run use one hub, at the point $p_W=(\aN,\Rey_N-10^{-24})$ and centre close to the
Tollmien--Schlichting eigenvalue there. Its lower bound on $\nu_2$ is carried to each node $\hat p$ and centre
$\hat\mu$ by the two transport bounds above.

\subsection{Contour rings}

A \emph{ring} is a complex polydisc $\Pi_r=\{(\alpha,\Rey)\in\mathbb C^2:|\alpha-\alpha_r|\le r_\alpha,\
|\Rey-\Rey_r|\le r_R\}$ about a real centre $p_r$ in the window.

\begin{lemma}[rings]\label{lem:ring}
Suppose: (i) $p_r$ lies in an even shifted cell; (ii) some real point in the interior of $\Pi_r$ has a node enclosure inside $\Gamma$;
(iii) $\nu_1(p,z)>0$ for every $p\in\Pi_r$ and every $z\in\Gamma$. Then for every $p\in\Pi_r$ exactly one even
eigenvalue $\lambda_\Gamma(p)$, counted with algebraic multiplicity, lies inside $\Gamma$, and none lies on $\Gamma$.
The function $\lambda_\Gamma$ is holomorphic in the interior of $\Pi_r$, continuous on $\Pi_r$, and satisfies
$|\lambda_\Gamma(p)-z_\Gamma|<200$; in particular $\Re\lambda_\Gamma<200$.
\end{lemma}

\begin{proof}
By (iii), $\Gamma$ lies in the resolvent set at every $p\in\Pi_r$, so the Riesz projection
\[
  P(p)=\frac1{2\pi i}\oint_\Gamma(z-\cL(p))^{-1}\,dz
\]
on the even subspace is defined and continuous on $\Pi_r$~\cite[III~\S6.4 and IV~\S3.4, Thm~3.16]{Kato}, and its rank, the total algebraic multiplicity of the even
eigenvalues inside $\Gamma$, is constant on the connected set $\Pi_r$. At $p_r$ the rank is at most $1$, by (i) and the
choice of $\Gamma$. At the point in (ii) it is at least $1$. So it is $1$ everywhere, and
$\lambda_\Gamma=\mathrm{tr}(\cL P)$ is holomorphic where $P$ is, in each variable separately~\cite[VII~\S1.3, Thm~1.7]{Kato}.
\end{proof}

Hypothesis (iii) is what a ring certificate proves. The circle is divided into arcs. At a recorded point $z_k$ near the
midpoint of each arc, a single Lehmann--Goerisch step at $p_r$ gives a lower bound on $\nu_1(p_r,z_k)$; its parameter $\rho$ comes from a
hub chain at $p_r$ that bounds $\nu_2$, carried to $z_k$ in $z$. The bound is then carried in $z$ to a disc about $z_k$ that contains the whole arc, and to the whole polydisc in $p$, by the two transport bounds; it must remain positive. The arcs must cover the circle
exactly. A ring is \emph{good} if all three hypotheses hold; for (ii) the anchor is a node of the first cell of that
ring. Excluding eigenvalues from a set by certified lower bounds of this kind is also the idea behind the eigenvalue
exclosures of Watanabe, Nagatou, Plum and Nakao~\cite{WNPN2014}.

\subsection{Interpolation cells}

An \emph{interpolation cell} is a lattice rectangle $C$ of the window, assigned to a good ring $r$ whose polydisc is
large enough: the Bernstein ellipses of $C$ in each variable, with parameters $\rho_\alpha,\rho_R>1$ fixed by the cell's
position in $\Pi_r$, lie in $\Pi_r$. On $C$ the function $\lambda_\Gamma-z_\Gamma$ is then holomorphic on these
ellipses and bounded by $200$.

\begin{lemma}[interpolation]\label{lem:interp}
Let $\tilde p$ be the tensor Chebyshev interpolant, of degrees $(n_\alpha,n_R)$, of the centres of node enclosures of
$\lambda_\Gamma$ at the Chebyshev points of $C$, each with radius $r_{ij}$. Then on $C$
\[
  |\lambda_\Gamma-\tilde p|\le E:=4\cdot200\Big(\frac{\rho_\alpha^{-n_\alpha}}{\rho_\alpha-1}
  +\Lambda_\alpha\frac{\rho_R^{-n_R}}{\rho_R-1}\Big)+\Lambda_\alpha\Lambda_R\,e,\qquad e\ge\max_{ij}(r_{ij}+c_{ij}),
\]
where $\Lambda$ bounds the Lebesgue constant of Chebyshev interpolation, $\Lambda_n=\tfrac2\pi H_n+1$ with $H_n$ the
harmonic number, and $c_{ij}$ bounds the difference between $\lambda_\Gamma$ at the recorded node point and at the
exact Chebyshev point.
\end{lemma}

\begin{proof}[Sketch]
The interpolation error in each variable is bounded by the classical estimate for functions analytic in a Bernstein
ellipse~\cite[Thm~8.2]{ATAP}; interpolating in $\alpha$ amplifies the error of the interpolation in $\Rey$ by at most the
Lebesgue constant $\Lambda_\alpha$~\cite[Thm~15.2]{ATAP}, and errors in the data propagate by the product of the two. Each node enclosure encloses
$\lambda_\Gamma$, since its disc is inside $\Gamma$ and $\lambda_\Gamma$ is the only eigenvalue there. The recorded node
need not be exactly the Chebyshev point; Cauchy's estimate on a disc in $\Pi_r$ bounds the derivative of $\lambda_\Gamma$
by $200$ divided by the radius, which gives $c_{ij}$.
\end{proof}

A cell then proves one of three things, from the Chebyshev coefficients $c_{kl}$ of $\tilde p$ and $E$:
\begin{itemize}
\item \emph{test G}: if $\Re c_{00}-\sum_{(k,l)\neq(0,0)}|\Re c_{kl}|-E>0$, then $\Re\lambda_\Gamma>0$ on $C$;
\item \emph{tests M$\pm$}: if the $\Rey$-derivative of $\Re\tilde p$ has a certified sign, the minimum of
$\Re\tilde p$ is on the top or the bottom edge, and an exact branch-and-bound on that edge polynomial shows it exceeds
$E$; again $\Re\lambda_\Gamma>0$ on $C$;
\item \emph{test IM}: an enclosure $[\Im c_{00}-\sum|\Im c_{kl}|-E,\ \Im c_{00}+\sum|\Im c_{kl}|+E]$ of $\Im\lambda_\Gamma$
on $C$. This is used only for the notch.
\end{itemize}

\subsection{The window cover}

\begin{prop}[the window]\label{prop:window}
Every point of $\W\setminus\Notch$ is stable.
\end{prop}

\begin{proof}
The 330 interpolation cells, each with test G or M$\pm$ and each assigned to a good ring, cover the closure of
$\W\setminus\Notch$; this is checked by an exact sweep in integer lattice coordinates. Let $p$ be a point of
$\W\setminus\Notch$. The odd sector is stable at $p$ by Proposition~\ref{prop:bulk}(b). In the even sector, $p$ lies in a
cell, so $\Re\lambda_\Gamma(p)>0$, and since $\Re\lambda_\Gamma(p)<200<230$, $\lambda_\Gamma(p)$ is the one even
eigenvalue with $\Re\mu\le230$ allowed by Proposition~\ref{prop:bulk}(b). Every other even eigenvalue has
$\Re\mu>230$.
\end{proof}

Propositions~\ref{prop:bulk} and~\ref{prop:window} together prove part~(1) of Theorem~\ref{thm:main}: an unstable point
with $0<\Rey\le\Rh$ lies in $\Notch$.

\begin{figure}[h!]
\includegraphics[width=\textwidth]{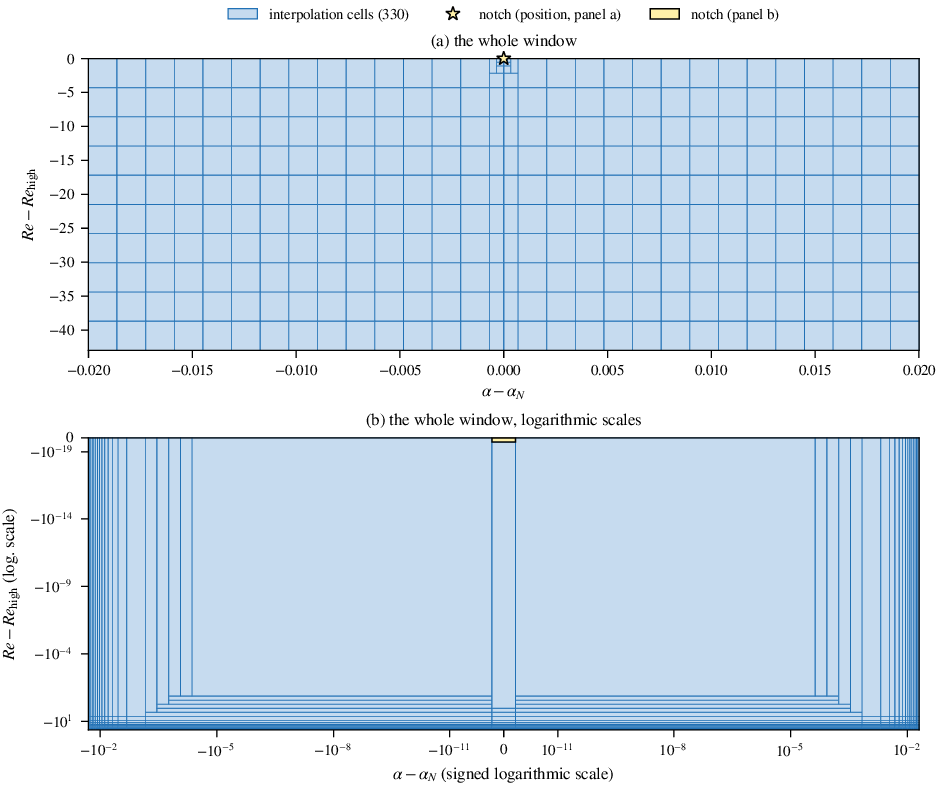}
  \caption{The tiling of the window by the 330 interpolation cells. (a) linear axes; the star marks the position of the notch, which is too small to see at this scale. (b) signed logarithmic axes; the notch (gold) measures $2w \approx 8.5\times10^{-13}$ by $W \approx 10^{-20}$; it is covered by one further cell.} \label{fig:tiling}
\end{figure}

Figure~\ref{fig:tiling} shows how the window is tiled. It is divided into a regular grid of $29\times10$ cells, each about $1.38\times10^{-3}$ by $4.3$, and each grid cell has its own contour ring; this accounts for the 290 rings.
The 280 cells of the outer 28 columns are used as they are: there $\Re\lambda_\Gamma$ is bounded away from zero, and the cell size is set by the interpolation. The central column contains the notch, and the region to be covered includes the strip of width $2w$ directly below it. In each of the nine lower rows the grid cell is therefore split into two half-width cells on either side of that strip, which is covered by cells of its own width. The grid cell containing the notch is subdivided further: near the neutral point $\Re\lambda_\Gamma$ tends to zero, the interpolation error $E$ must stay below it, and the cells next to the notch shrink in $\alpha$ to the width of the notch itself, about $8.5\cdot10^{-13}$, while in $\Rey$ none is less than about $0.13$ high (panel (b)). The central column has 50 cells in all, which share its 10 rings.

\subsection{The notch, and parts (2)--(4)}

One further interpolation cell has as its rectangle the closure $\overline\Notch$ of the notch, and uses test IM. Its ring
$\Pi_{15}$ contains $\overline\Notch$ in its interior, so $\lambda_\Gamma$ is defined and continuous on
$\overline\Notch$, and on $\overline\Notch$ every other eigenvalue has $\Re\mu>0$ (the other even ones $\Re\mu>230$).
\begin{itemize}
\item \emph{Part (2).} One node of the notch cell is exactly the point $(\aN,\Rh)$. Its enclosure has centre with
real part $\approx-9.71\cdot10^{-27}$ and radius $\approx2.07\cdot10^{-27}$, so its eigenvalue has
$\Re\mu\le-7.6458\cdot10^{-27}<0$. These values are exact dyadic numbers, and the inequality is decided exactly.
\item \emph{Part (3).} The unstable points with $\Rey\le\Rh$ are exactly the points of $\overline\Notch$ where
$\Re\lambda_\Gamma\le0$; by part (1), any such point lies in $\Notch$ itself. This set is closed in the compact set $\overline\Notch$, because
$\lambda_\Gamma$ is continuous, and it is nonempty by part (2). So $\Rey$ attains its minimum $\Rey_c$ on it, and
part (1) gives $\Rey_c>\Rey_{\rm low}$ and $|\alpha_c-\aN|<w$.
\item \emph{Part (4).} At a minimiser $p_c$, $\Re\lambda_\Gamma(p_c)<0$ would, by continuity at fixed $\alpha_c$, give an
unstable point with smaller $\Rey$. So $\lambda_\Gamma(p_c)=i\omega_c$. It is the only eigenvalue with $\Re\mu\le0$, and
it is simple and even. Test IM gives $\omega_c\in[\mathrm{imlo},\mathrm{imhi}]$ with $\mathrm{imlo}>0$, and dividing
by the extreme values of $\alpha\Rey$ on the box gives the bounds $c_\pm$ on $c_{r,c}=\omega_c/(\alpha_c\Rey_c)$.
\end{itemize}

\paragraph{In the run of record} The window certificates are one hub, 290 rings and 331 interpolation cells,
including the notch cell, 622 decision files in all. Every ring is good and every cell passes.

\subsection{Uniqueness and localisation of the critical wavenumber}\label{sec:unique}

The notch cell gives more than the enclosure of $\Im\lambda_\Gamma$. Write $F(\alpha,\Rey)=\Re\lambda_\Gamma(\alpha,\Rey)$
for real points of $\Pi_{15}$, and $I=[\aN-w,\aN+w]$.

\begin{lemma}[uniqueness]\label{lem:unique}
With $F$ and $I$ as above, the following hold.
\begin{enumerate}
\item[(a)] $F(\alpha,\Rey_c)\ge0$ for every $\alpha\in I$.
\item[(b)] If $\partial_\alpha^2F\ge m>0$ at every point of $\overline\Notch$, the critical wavenumber is unique.
\item[(c)] If moreover $|\partial_\alpha F(\aN,\Rey)|\le B_1$ for every $\Rey\in[\Rey_{\rm low},\Rh]$, then
$|\alpha_c-\aN|\le B_1/m$.
\end{enumerate}
\end{lemma}

\begin{proof}
(a) If $F(\alpha',\Rey_c)<0$, then by continuity $F(\alpha',\Rey_c-\epsilon)<0$ for small $\epsilon>0$; the point
$(\alpha',\Rey_c-\epsilon)$ lies in $\Pi_{15}$, so $\lambda_\Gamma$ there is an eigenvalue with negative real part, and the
point is unstable at a Reynolds number below $\Rey_c$, which is impossible. (b) By part~(4), every critical
wavenumber is a zero of $F(\cdot,\Rey_c)$ in the interior of $I$. If there were two, $a<b$, strict convexity would give
$F((a+b)/2,\Rey_c)<0$, contradicting (a). (c) By (a), $\alpha_c$ is an interior minimum of $F(\cdot,\Rey_c)$, so
$\partial_\alpha F(\alpha_c,\Rey_c)=0$; the mean value theorem gives $m|\alpha_c-\aN|\le|\partial_\alpha F(\aN,\Rey_c)|\le
B_1$. The bound in (c) must hold for every $\Rey$ in the range, because $\Rey_c$ is known only to lie in it.
\end{proof}

Both hypotheses are certified from the six node enclosures of the notch cell, which has degree $2$ in $\alpha$ and $1$ in
$\Rey$. The second $\alpha$-derivative of the interpolant is, on each row of nodes, the second difference of the node
centres divided by $w^2$, and is affine in $\Rey$, so its minimum over the cell is the smaller of the two row values.
From it we subtract explicit bounds on the second derivative of the interpolation error: the Chebyshev tail in
$\alpha$, from the coefficient bound $|a_k|\le2\cdot200\,\rho_\alpha^{-k}$ on the Bernstein ellipse~\cite[Thm~8.1]{ATAP}, the aliasing identities~\cite[Thm~4.1]{ATAP}, and
$\|T_k''\|_\infty=k^2(k^2-1)/3$; the interpolation error in $\Rey$; and the node radii. The first derivative at
$\alpha=\aN$ is bounded in the same way. With $w\approx4.2\cdot10^{-13}$ against a polydisc radius of about
$1.7\cdot10^{-3}$, the error terms are tiny: the run gives
\[
  m\ge2155.13\quad(\text{error budget }0.38),\quad B_1\le1.21\cdot10^{-14},\quad
  \delta=B_1/m\le5.58\cdot10^{-18},
\]
which proves part~(5). Restricting the enclosure of $\Im\lambda_\Gamma$ to the strip $|\alpha-\aN|\le\delta$ and dividing
by the extreme values of $\alpha\Rey$ on it gives part~(6). The numbers agree with the numerical estimate
$\partial_\alpha^2\Re\lambda_\Gamma\approx2155.5$ at $(\aN,\Rh)$.

No new eigenvalue computation is involved. The inequalities are decided in exact rational arithmetic by a separate
trusted program of 1{,}152 lines, which reuses the assembler's big-rational and hashing modules unchanged and is bound
by hashes to the files of the run of record; it is checked by mutation tests, by an independent re-implementation in
Python, and by a calibrated review of the mathematics (Section~\ref{sec:verification}).

\section{The certified computation}\label{sec:computation}

The mathematics of Sections~\ref{sec:ends}--\ref{sec:window} reduces Theorem~\ref{thm:main} to finitely many
inequalities between explicit matrices and numbers. This section describes how those inequalities were found, decided
and combined. The design separates the work that needs to be trusted from the much larger work that does not.

\subsection{Three programs}

\paragraph{Generators (untrusted)} Two generators, \texttt{x5\_\allowbreak c3cert} for the bulk and the shifted cells and
\texttt{lg\_\allowbreak ncert\_\allowbreak y4} for the window, do all the searching: they choose the Lyapunov data $(\varphi,k)$, the homotopy parameters, the
Lehmann--Goerisch shifts $\rho$, the contour arcs, the nodes and the interpolation degrees, using floating-point,
quadruple-precision and Arb ball arithmetic. Each job writes a \emph{certificate}: a text file in a fixed grammar that records
every choice that defines what is claimed (the record's literals, the shift $\sigma$, the parameters of every chain
step, the values $\rho$ and $\theta_k$, the claimed bounds, the node points and centres). A certificate is
self-contained: its meaning does not depend on the generator, and nothing in it is taken on trust.

\paragraph{Checker (trusted)} The checker, \texttt{y2\_\allowbreak check}, reads only certificate files and exact data, and
nothing else. It rebuilds every matrix it needs, from Galerkin and Gram matrices to Goerisch data, in ball arithmetic
with Arb~\cite{Arb}. The basis consists of Chebyshev polynomial combinations that satisfy the clamped conditions~\cite{Shen1995},
so every operator and inner product is an exact polynomial operation on exact dyadic coefficients. The checker then
decides a fixed list of inequalities, one per hypothesis of the lemma that the record instantiates, and writes a
\emph{decision file}: one line per test, \texttt{PASS} or \texttt{FAIL}, and a final verdict. It makes no choices.

\paragraph{Assembler (trusted)} The assembler, \texttt{y2\_\allowbreak assemble} (called T11 in the record), reads the plans, the box file, a declaration of the builds used, the
decision files, and the generators' logs, which it scans for warnings that would disqualify a record. It uses only exact integer, dyadic and rational arithmetic, with no floating point and no ball
arithmetic. It accepts a record only if its decision file passed and was written by the declared build of the
checker, and only if the record's literals are exactly those of the plan. It then runs the exact coverage tests
(Section~\ref{sec:coverage}), the window binding and coverage, and the notch tests, 17 checks in all. Only if every
check passes does it print the theorem, with the exact rationals $c_\pm$, and a list of SHA-256 hashes of every input
it read.

\subsection{Two rules}

Two rules make the checker's verdicts rigorous regardless of how the certificate was produced.

\paragraph{Decisions} Every rigorous decision is the result of one of a small set of Arb predicates: a ball is
certainly positive, nonnegative or negative; a ball certainly contains a given interval in its interior; or a
Hermitian matrix is certainly positive definite, tested by an Arb Cholesky factorisation of its real symmetric
embedding. Every such test is written so that its failure makes the record fail. (The reviews found two further decisions
written differently, a test that a ball excludes zero and a string match on a verdict; both were checked to be
sound.) If a ball becomes too wide to decide,
or an operation is undefined (for example, division by a ball that contains zero, which gives a non-finite ball), the
test fails; it never passes by default.

\paragraph{Helpers} Some quantities affect only how tight a bound is, not whether it is valid: trial vectors, the
correction matrix in the Lehmann--Goerisch step, eigenvector bases, column scalings. The checker computes these
itself, with deterministic quadruple-precision helper routines inside the checker binary, and inserts the results
as exact dyadic numbers. The lemmas allow any such objects, and every inequality is decided for the objects actually
inserted. So a wrong helper result can make a true statement fail, but it can never make a false one pass. No helper
output selects $\rho$, $\theta_k$, an index, a reference entry or a verdict; those come from the certificate and are
checked.

\paragraph{Build identity} The checker prints the SHA-256 of its own sources and compile commands in every decision
file. The assembler accepts only decision files whose build is declared, requires the set of builds used to equal the
declared set, and refuses to run unless its own SHA-256 implementation passes known-answer tests.

\subsection{The size of what is trusted}

The trusted code has 11{,}004 lines (10{,}695 of Fortran and 309 of C): the checker 7{,}653 and the assembler 3{,}351.
The check of parts~(5) and~(6) adds one trusted file of 1{,}152 lines (Section~\ref{sec:unique}). By role, for the
main proof:
\begin{center}
\begin{tabular}{lr}
\hline
exact and ball arithmetic (wrappers of Arb, big integers, rationals) & 1{,}928\\
input and output, grammar, hashing, provenance & 1{,}874\\
the boundary to the helpers & 261\\
self-tests & 257\\
checking logic: the checker & 4{,}743\\
checking logic: the assembler & 1{,}941\\
\hline
\end{tabular}
\end{center}
The untrusted code is larger: the generators have 15{,}926 lines, the helper routines inside the checker 735, and
the driver scripts about 5{,}600. Only about 2{,}000 lines decide inequalities in arithmetic. The rest of the
trusted code is logic that maps lemmas to tests, and it was reviewed against the mathematics in the calibrated reviews of
Section~\ref{sec:verification}.

\paragraph{Software} Arb 2.22.1, FLINT 2.8.4 and gfortran 11.4.0, on Ubuntu 22.04; the exact packages are listed in the
record~\cite{proofrecord}. The helper routines use quadruple precision
(\texttt{-fdefault-real-16}). No decision depends on them.

\subsection{The run}

\begin{center}
\begin{tabular}{lr}
\hline
bulk jobs (27 plan parts) & 2{,}613\\
\quad energy columns (even / odd) & 444 \ (234 / 210)\\
\quad plain cells (even / odd) & 3{,}026 \ (2{,}393 / 633)\\
shifted cells (even / odd) & 22 \ (11 / 11)\\
window hub & 1\\
contour rings & 290\\
interpolation cells & 330\\
notch cell & 1\\
\hline
certificates and decision files & 3{,}257\\
Lehmann--Goerisch steps in stage A of the cells & 54{,}468\\
hub steps (rings and window hub) & 3{,}773\\
checks of the assembler & 17, all passed\\
decisions of the uniqueness check & 14, all passed\\
\hline
\end{tabular}
\end{center}

Generating the certificates took about 550 core-hours and checking them about 200 core-hours. The jobs, all
single-threaded, ran mostly overnight and at weekends on seven four-core desktop and laptop PCs, of about the speed of
an Intel Core i7-7700. All records were accepted; no record was rejected. The run of record is that of 14~October
2026, archived with every input and output (Section~\ref{sec:availability}). The uniqueness check (Section~\ref{sec:unique})
was run on 25~November 2026 on the archived files of that run, and is archived separately.

\paragraph{Reproducing the run} The trusted programs were rebuilt from the archive and a 25-file supplement checked against the archive's own
hashes (Section~\ref{sec:verification}), in a container holding only
the pinned compiler and libraries, with no network and the archive mounted read-only. The rebuilt binaries are
bit-identical to those of the run. They re-checked all 3{,}257 certificates, in about 106 core-hours (18 hours on one
six-core Intel Core i5-9400, six jobs in parallel), and every decision file is identical to the archived one apart
from wall-clock times and the name of a temporary file. The re-assembly reproduces the assembler's output byte for
byte, including the theorem and $c_\pm$.

\section{How the proof was verified}\label{sec:verification}

A computer-assisted proof can fail in more ways than a proof on paper. We organised the verification around five
requirements, and this section reports, for each, what was done and what was found.
\begin{itemize}
\item[R0] The statement is the right one: it says what is claimed about plane Poiseuille flow, and no more.
\item[R1] The mathematics is correct: every lemma is proved, and every external theorem is used within its hypotheses.
\item[R2] The code matches the mathematics: each test the checker and the assembler make is the hypothesis it is meant
to decide, with the right inequalities, indices and constants.
\item[R3] No certificate can pass incorrectly: the tests fail on wrong data.
\item[R4] The archived run is the run that was checked.
\end{itemize}

\paragraph{How the verification was organised} We chose the problem and wrote the original Chebyshev--Galerkin
discretisation and the critical-point finder with which the reference point $(\aN,\Rey_N)$ was first located, about
one per cent of the final code. Everything else, the generators, the checker, the assembler, the driver scripts,
the proofs, the technical record and the reviews, was drafted by large-language-model (LLM) sessions. One
coordinating session planned the work: it divided it into tasks, wrote a self-contained brief for each, reviewed what
came back, and kept a log of the project and of its methods. Each task was then carried out by a fresh session that
worked only from the files named in its brief.

The authors acted as executors and final readers. All code was compiled and run by us, on our own machines; no part of
the computation was run by a model, and no model had access to those machines. We read every brief before it was
used and every result before it was accepted, and decided what was accepted. We read the trusted code of Part~I
(the energy columns, the cells and the bulk cover, about 2{,}000 lines) line by line against the mathematics.

What each session could see was controlled deliberately. The independent checkers in Python were written from the
specifications only, by sessions that never saw the Fortran or C source. Each calibrated review was a separate
session, given only the material to be reviewed; the copy with planted defects and its sealed key were prepared by
yet another session, and the key was never given to a reviewer.

\subsection{Mathematics (R0, R1)}

Every lemma is proved in the technical record~\cite{proofrecord}, with a companion document of proofs for the points a
reader is most likely to question: closedness and the discrete spectrum, the use of the Lehmann--Goerisch theorem and of
Lahmann and Plum's Theorem~2.1 within their hypotheses, the Riesz projections at complex parameters, and the exact
expansion in $d$. The mathematics of parts (1)--(4) was reviewed twice by calibrated adversarial review (REVM, REVM2; below), once
before and once after a revision of the proofs; the mathematics of parts (5) and (6) was reviewed separately (REVU). Independently of these reviews, we checked the proofs in the technical record carefully, re-deriving the mathematics where necessary to confirm that each argument is sound.

\subsection{Calibrated adversarial review (R1, R2)}

The trusted code and the proofs were reviewed in ten rounds by LLM reviewers that had not seen the work produced. The
difficulty with any review is knowing how much it would have caught. We measured that directly: before each round, a
separate session planted a number of defects in a copy of the material, and recorded them in a sealed key that the
reviewer never saw. The reviewer was told only that defects might be present, and was asked to derive what each part
should be before reading it. The round was scored against the key afterwards.
\begin{center}
\begin{tabular}{llr}
\hline
round & scope & planted defects found\\
\hline
REV0 & foundations & 6/6\\
REV1 & Part I: energy columns, cells, the bulk & 7/7\\
REV2 & cells & 7/7\\
REV3a & singular-value bounds, hub, rings & 7/7\\
REV3b & nodes, interpolation, notch & 7/7\\
REV4 & assembler & 7/7\\
REVM & mathematics & 6/6\\
REVM2 & proofs of the revised mathematics & 4/4\\
SPEC1-R & specification table & 6/6\\
REVU & uniqueness and localisation (Section~\ref{sec:unique}) & 6/6\\
\hline
total & & 63/63\\
\hline
\end{tabular}
\end{center}
Six of the planted defects were \emph{consistent-specification} defects: the same wrong formula placed identically in
the proof and in the code, so that the two agree with each other and only a derivation from first principles reveals
the error. One, in REV1, changed $\tanh$ to $\coth$ in the odd buckling equation in both places. All six were found.

Calibration measures a reviewer's sensitivity to the kinds of error planted. It does not show that no unplanted error
remains, and we do not claim that it does. Its value is that a review which finds every planted defect is far more
likely to have found the real ones of the same kinds.

\paragraph{The specification table} Every hypothesis of every lemma was mapped to what establishes it: a test of
the checker or the assembler (with its file and lines), a proof, run data, or the trust base. The table has 382 rows.
In 368 the text and the code agree exactly; in 6 the code tests more than the text requires; 4 differ in wording only;
and in 4 the text and the code differ, none of them affecting soundness. The rows that are established by run data or
by the trust base are listed in Section~\ref{sec:limits}.

\subsection{What the reviews found}

Besides the planted defects, the reviews found real ones. None affected the run of record, and each was resolved
either by a check on the production data or by a hardened assembler. Examples:
\begin{itemize}
\item The assembler read decision-file lines into a fixed buffer of 4096 characters, so a longer line would have been
truncated without notice. The longest line in the run is 523 characters.
\item The notch's decision file was not tested to import its hub bound from the window hub. We checked that it
does, with exactly one such import.
\item The interpolation cells use 128-bit integer arithmetic, which is safe only for lattice literals below $2^{125}$.
The checker does not test this; the largest literal in the plan has 25 digits (82 bits).
\item The proof of the first stage of the cell certificates needs a special argument when a homotopy step has
parameter $0$. None of the 54{,}468 steps has.
\end{itemize}
A hardened assembler was then written that tests these conditions and others of the same kind, and refuses inputs
that violate them. On the inputs of the run of record it reproduces the original output exactly, apart from its own
build identity, the lines of its new tests, and the hash lines of its own files and of the manifest.

\subsection{Testing (R3)}

\paragraph{Mutation tests} Certificates and inputs were altered deliberately, each in one way that a correct checker
must reject, and re-hashed so that the rejection could not come from a hash mismatch: for example, a homotopy step that
takes $\rho$ from too high an index, a claimed bound raised by $25\%$, a node centre moved by $2^{-66}$ in relative
terms, an interpolation cell whose ellipse leaves its polydisc, a cell edge moved by one unit in the last place,
an undeclared build. Every mutant was rejected by the test the lemma predicts. The assembler's suite of 17 mutants is
caught in full; for the hardened assembler, 24 further crafted inputs are all refused, of which the original assembler
accepted 18. The Arb predicates were tested on 99 boundary cases (touching and straddling balls, tiny radii, singular
and nearly singular matrices). For the uniqueness check, nine mutants (among them a node value that makes the curvature
bound negative, an inflated data-error bound, a duplicated node record and a broken hash link) are all refused at the
predicted test, and a control that swaps the two outer rows of nodes passes with identical values.

\paragraph{Independent checks in Python} Separate checkers were written in Python, from the specifications only,
by sessions that never saw the Fortran or C source. They recompute the Lehmann--Goerisch bounds, the cell tests, the
window certificates and the whole assembly with independent code (python-flint and exact fractions).
\begin{itemize}
\item All 683 Lehmann--Goerisch claims of the regression certificates agree with the checker's certified values to 22
digits; on a production sample of 16 jobs, 11{,}784 decisions agree, with 0 failures.
\item On the window hub, ring 15, cell 37 and the notch cell, the independent values agree with the checker's to 18--21
digits, including the enclosure of $\Im\lambda_\Gamma$ on the notch and the instability bound at $(\aN,\Rh)$.
\item The independent assembly, run on the final set of decision files, reproduces every verdict of the assembler,
$c_\pm$ as exact rationals, and the theorem: all 26 of its checks pass, and its theorem, $c_\pm$, the enclosure
of $\Im\lambda_\Gamma$ on the notch and the instability bound at $(\aN,\Rh)$ agree exactly with the assembler's. It
does not include three rejection tests that were added to the assembler last; we checked those three
conditions directly on the production files.
\item An independent Python check of the uniqueness computation, written from its specification only, re-derives every
bound, repeats the hash binding (adding one link that the trusted program leaves out), and agrees with the trusted
program on every decision; the curvature bound, the first-derivative bound and $\delta$ agree exactly as rationals, and
every printed rounding is identical.
\end{itemize}

\paragraph{Comparison with an earlier proof} An earlier proof of parts~(1)--(3), completed on 7~October 2026,
certified the same box with a different treatment of the window and without recorded step data
(Section~\ref{sec:discussion}). The two proofs share only the box
decimals; every certificate of the present proof is certified from its own data. Their instability certificates at
$(\aN,\Rh)$ agree: the centres of the two enclosures differ by about $7\cdot10^{-31}$ in the real part.

\subsection{Reproducibility (R4)}

The run of record is archived in 16{,}594 files, with a SHA-256 list; with the 25-file supplement described below, the
deposit holds every input and output, and the assembler's output lists the hash of every file it read. We then tried to rebuild the trusted programs from the archive alone, in a
container with only the pinned compiler and libraries, no network, and the archive mounted read-only
(Section~\ref{sec:computation}). This exposed gaps in the archive: the project makefile, which sets the compiler flags,
22 generator logs and two item lists had not been archived. They were supplied in a separately hashed supplement, and
each is verified against hashes that the archive itself records: the flags reproduce the recorded build identities
before compilation, the logs reproduce the assembler's hash over them, and the item lists regenerate the archived
manifest byte for byte. With them, the rebuilt binaries are bit-identical to those of the run, all 3{,}257 decision
files are reproduced, and the assembler's output is reproduced byte for byte. The uniqueness check reads the archived
files of the run, which it identifies by their hashes in the archive's own list, and its inputs, sources, output and
cross-check are archived together, with their own hash list.

\section{What is not established by code}\label{sec:limits}

Every hypothesis of every lemma is established by one of four means: a proof, a test made by the checker or the
assembler, a property of the run of record, or the trust base. The specification table in the archive maps each of the
382 hypotheses to one of these. This section lists the last two kinds in full. Each item holds in the run of record, by
the evidence given; none is a mathematical assumption. Where the hardened assembler (Section~\ref{sec:verification})
tests an item, this is noted; it was run on the inputs of record as a confirmation, and it reproduces the assembler's
output.

\subsection{Properties of the run of record}

{\small
\begin{longtable}{>{\raggedleft}p{0.04\textwidth}>{\raggedright}p{0.54\textwidth}>{\raggedright\arraybackslash}p{0.32\textwidth}}
\toprule
& property & evidence\\
\midrule\endhead
1 & The window hub sits at $(\aN,\Rey_N-10^{-24})$, so its Reynolds number is positive. (Its $\alpha>0$ is decided by
the checker.) & the hub's decision file, hash-pinned\\
2 & The notch cell imports its hub bound from the window hub, and every interpolation-cell and notch file has exactly
one hub import. & checked by the authors; tested by the hardened assembler\\
3 & The contour radius satisfies $0<200<\sigma=230$. & window plan, hash-pinned; tested by the hardened assembler\\
4 & Every integer literal of the interpolation cells is below $2^{125}$ (the largest has 25 digits, 82 bits), so the
checker's 128-bit integer arithmetic cannot overflow. & window plan, hash-pinned; the binding of the literals is
decided\\
5 & The analytic-ends line is present in the plan (in all 27 parts, identical). & checked by the authors; tested by the
hardened assembler\\
6 & The window plan has at least 15 rings (it has 290), so the notch's ring exists. & assembler output; tested by the
hardened assembler\\
7 & No decision-file line is longer than 4096 characters (the longest has 523). & checked by the authors; tested by the
hardened assembler\\
8 & No generator-log line is longer than 8192 characters (the longest of 6{,}839 logs has 321). & tested by the
hardened assembler\\
9 & No list of logs in the manifest is longer than 2048 characters (the longest manifest line has 559). & tested by the
hardened assembler\\
10 & The lines of the declaration, the box file, the window plan and the plan parts fit the assembler's buffers (the
longest has 248 characters). & checked by the authors; hash-pinned\\
11 & Cell identifiers are distinct; no shifted cell is listed twice; each decision file has exactly one final verdict;
no file is marked as non-production; the list of hashed inputs is nonempty and every file in it is readable. &
checked by the authors; tested by the hardened assembler\\
12 & The build-identity token has at most 64 characters, and every failure line starts in column~1. & tested by the
hardened assembler\\
13 & No stage-A step of a cell certificate has homotopy parameter $0$ (none of 54{,}468); the case is in any event
covered by a separate argument. & checked by the authors\\
14 & No hub step has parameter $0$ (none of 3{,}773); likewise covered by a separate argument. & count of the run of
record\\
15 & No window decision file contains a cell-form check (none of 622), so every stage-A chain is in a bulk or
shifted-cell file. & checked by the authors\\
16 & No stage-B step of a cell certificate uses the optional ``weak''-column variant of stage B (none in
2{,}613 jobs). This is not needed: the variant is also proved, and the checker tests it. & checked by
the authors\\
17 & The outputs: 17 checks passed and none failed (the assembler's gate is ``no failure''), the printed $[c_-,c_+]$,
and the counts of the plans. & assembler output\\
18 & The properties above that no test covers, confirmed again by the hardened assembler's re-assembly. & the authors'
run, 13~November~2026\\
\bottomrule
\end{longtable}}

\subsection{The trust base}

The proof also relies on the following, as any computation does.
\begin{itemize}
\item \emph{Arb's semantics.} Every operation returns a ball that contains the exact result, and the predicates used
are sound. In particular, dividing by a ball that contains $0$ gives a non-finite result, so every later predicate
fails; several positivity conditions rely on this.
\item \emph{The software:} Arb 2.22.1, FLINT 2.8.4, gfortran 11.4.0,
and the declared builds of the checker, the assembler and the uniqueness check.
\item \emph{Provenance:} the decision files are the output of the declared build, as their build-identity lines record.
\item \emph{The inputs:} the hash-pinned inputs, including the decimal constants of the box.
\item \emph{An earlier proof} is used only as a cross-check; nothing in the present proof depends on it.
\item \emph{Scope:} the theorem concerns the two-dimensional Orr--Sommerfeld problem. Squire's theorem is used only to
interpret the result, not in the proof.
\end{itemize}

\section{Discussion}\label{sec:discussion}

\paragraph{What the theorem does and does not say} The theorem concerns the linear normal-mode problem in two dimensions, and Reynolds numbers up to $\Rh$. It says nothing about the upper branch of the neutral curve, about nonlinear or subcritical transition, or about the transient growth that non-normality allows below $\Rey_c$. Within its scope it is complete: every point with $\Rey\le\Rh$ outside the box is shown to be stable, the critical point is unique, and the neutral mode there is identified. Uniqueness came at no extra computational cost: the curvature of $\Re\lambda_\Gamma$ in $\alpha$, about $2.2\cdot10^3$, is certified from the same six node enclosures that give the wave speed (Section~\ref{sec:unique}), so $\Re\lambda_\Gamma$ is strictly convex in $\alpha$ across the notch and the critical wavenumber is a simple minimum, located to within $5.6\cdot10^{-18}$ in $\alpha$. The theorem does not say whether $\aN$ itself is the critical wavenumber, only how close to it the critical wavenumber lies.

\paragraph{How the project grew} This paper grew out of earlier work on a no-slip Chebyshev basis for two-dimensional channel flow with one bumpy wall~\cite{AuthorNSCmethod}. The Galerkin basis developed there proved very accurate with a moderate number of modes, and so it was then used to compute Orszag's critical point to high precision~\cite{AuthorQuad}. That raised the question of whether the computation could be made rigorous. The first idea was to enclose the point with interval arithmetic, and to show that the super-exponential convergence of the
basis gave an explicit truncation bound for a given number of modes. The second step turned out to be the hard part. For a general eigenfunction there is no evident way to prove that the truncation error falls below a given level, and the indications were that a bound of that kind would need several thousand modes, which is computationally out of reach. Along the way a second question was added: can one prove that Orszag's critical point is the lowest unstable point?

The attempt began in mid-August 2026, and the obstacles were dealt with as they arose: the operator is not self-adjoint; there are infinitely many eigenvalues; Galerkin approximations give upper bounds where lower bounds are needed; and a statement over an unbounded parameter region needs counting arguments, not pointwise enclosures. Before the Lehmann--Goerisch bounds, three approaches built on a priori, function-independent estimates were tried at the reference point. A coercivity estimate in the framework of spectral approximation theory~\cite{BabuskaOsborn1991} fell short of what was needed by about four orders of magnitude. The Newton--Kantorovich verification method of Watanabe, Plum and Nakao~\cite{WPN2009}, which they had used to prove instability at $\Rey=5775$, did not close at $128$ modes with the projection-error constant we derived for our basis, and our estimates suggested that several thousand modes would be needed; this was not pursued once the Lehmann--Goerisch route worked. For the Gegenbauer-basis method of Breden, Cadiot and Zurek~\cite{BredenCadiotZurek2026}, a rough scaling estimate, without its constants, suggested a number of modes of order $10^{11}$. In each case the a priori estimate has to absorb the large convective term of the Orr--Sommerfeld operator, which is strongly non-normal at $\Rey\approx5772$. The Lehmann--Goerisch bounds of Lahmann and Plum~\cite{LP}, which are built from computed approximate eigenfunctions and contain no worst-case estimate over the whole space, avoided this. The first complete proof was built in three stages: the problem at the fixed wavenumber $\aN$, the neighbourhood of the critical point, and then the rest of the parameter plane. The last stage was costed before it was built. Extending the window's method to the whole plane would have needed some $18{,}000$ CPU-days. The observation that the energy form is affine in $a$ and nondecreasing in $\alpha$ reduced the bulk to a one-parameter family of certificates, which cost about $17$. The saving came from mathematics, not hardware.

During that work an audit of the homotopy code found an invalid Lehmann--Goerisch retry: after a failure, a step was repeated with one fewer trial function at the same Lehmann parameter, which the index rule does not allow. The affected results were re-certified, a search of every log confirmed that nothing in the final proof depended on the retry, and the first proof was assembled on 7~October 2026. But the episode showed that a proof whose steps were decided inside a large certifier needed an independent check. The first proof had kept only its final bounds, not the data of each step, so it could not be re-checked from what was stored.

The proof presented here was built over the following week, with its run of record on 14~October. It reuses the first proof's coverage plans only as layouts, regenerates every certificate with its step data, and has every step decided by the small trusted checker of Section~\ref{sec:computation}. It is also simpler. With the shift $\sigma=230$, Lemma~\ref{lem:inertia} lets each contour ring certify its own eigenvalue count, which removed a global counting argument and an axis-exclusion step that the first proof needed. When the bulk was regenerated, all $3{,}470$ records reproduced the first proof's verdicts and bounds with no differences. Building the second proof found several defects in specifications and bookkeeping, none of them in the first proof's results: an enclosure on the notch that ranged over an empty set of cells; a scaling chosen by untrusted code that defined coordinates but was not recorded;
and decision files that did not name the certificate they decided. The second of these was found by an independent Python checker, written from the specification without reading the Fortran, so that an error common to both programs would not go unseen. Each defect was fixed, and mutation tests were added for the first two and for the invalid retry. The two proofs now share only the decimal centre of the box as a certified input, and they agree independently on the instability at $(\aN,\Rh)$.

The result is larger than one might expect for a single number: about eleven thousand lines of trusted code and sixteen thousand of untrusted generators, some $3{,}300$ certificates, about $750$ core-hours of computation, and a technical record of 37 pages, with a verification history of ten more. From the start to the run of record took about two months; the independent re-checks, the clean-room rebuild and this paper have taken seven weeks since.

\paragraph{Working with language models} Apart from choosing the problem and guiding the project, the authors' work fell into two parts. The first was active scepticism. Every claim, whether about the code or the mathematics, was met with a request for a check we could run ourselves: a regression against earlier results, a
mutated certificate that the checker had to reject, a search of the logs for a forbidden event, or a run with an option switched off to show that the output did not change. The mutation tests of Section~\ref{sec:verification} began in this way. The second was staying in the middle of the computation. The models wrote code but never compiled or ran it. We downloaded, compiled and ran every program on our own machines, and passed the results back. This slowed the work: the trusted kernel alone took six rounds of compile-and-fix, several of them for names that differed
only in case, which Fortran treats as the same. But each round was a check that no model could skip. It also meant that we became familiar with the terminology, the methods and the structure of the code, even where we did not yet follow every argument, and without that familiarity the final review would have been almost impossible. Letting the whole project run unattended, with the models compiling and executing their own code, would have been faster, but the result would have been much closer to a black box, both to its readers and to its authors. In our experience the slower arrangement gave more accurate results and a better understanding of them, and we would choose it again.

Some of what went wrong is instructive, because each failure led to a safeguard that is now part of the method.
\begin{itemize}
\item A working session once used an outdated version of the proof document. Afterwards every brief named its input files, and the files' hashes were checked.
\item A copy of the material with planted defects once reached a session that was meant to fix real problems; two of its proposed changes had to be discarded. Since then, seeded material and sealed keys are kept out of every file set sent to a session.
\item Sessions corrected each other: in one case a working session showed that a claim in its brief had the direction of an implication the wrong way round.
\item The archive of the run of record was complete by its own hash list, yet lacked 25 files needed to rebuild it. Only an actual rebuild, from the archive alone, showed this.
\end{itemize}
Such lessons were added to a methodology document, a list of requirements for the work that followed.

\paragraph{What may transfer} Three features of the method do not depend on plane Poiseuille flow, or on the use of language models.
\begin{itemize}
\item \emph{A small trusted checker.} Untrusted generators may use any heuristics; only the checker must be right, and it can be small enough to read. This is what made line-by-line review, independent re-implementation and a bit-identical rebuild possible.
\item \emph{Calibrated review.} Planting defects in a copy of the material, under a sealed key, measures how much a review would catch, and consistent-specification defects (the same wrong formula in the proof and in the code) test the part of a review that matters most. Any computer-assisted proof could be reviewed this way. We acknowledge that this in no way guarantees all errors will be found; it may be that LLMs are very good at finding just the sort of defects that an LLM would plant.
\item \emph{Reproducibility by rebuilding.} Hashes show that files have not changed; only a rebuild from the archive alone shows that the archive is sufficient.
\end{itemize}
The mathematical ingredients (energy columns and Lyapunov inertia with Lehmann--Goerisch bounds, contours at complex parameters with Chebyshev interpolation) apply to other linear stability problems for parallel flows with a critical point. Computer-assisted proofs are by now well established in analysis and differential equations~\cite{Tucker2002,Rump2010,GomezSerrano2019,NPW2019}; recent work encloses the spectra of linearisations to decide the stability of stationary solutions~\cite{BredenCadiotZurek2026}, and formal proof~\cite{Hales2017} offers a different route to the same kind of confidence.

\paragraph{Relation to concurrent work} Watanabe, Nagatou, Plum, Kinoshita and Nakao have independently carried
out computer-assisted proofs toward the critical Reynolds number, by their own methods, continuing the programme
of~\cite{WPN2009,WNPN2011,WNPN2014,Kinoshita2026}. Their results have been presented at conferences in Japan and
abroad~\cite{WatanabeReCAP2022}, and a manuscript, ``Computer-assisted proofs toward the critical Reynolds number for the Orr--Sommerfeld
problem'', is in preparation (Y.~Watanabe, personal communication, November 2026; supplementary material at
\url{https://ri2t.kyushu-u.ac.jp/~watanabe/RESERCH/CODE/OS/lemma41.pdf}, accessed November 2026). Their approximate critical point
and ours, obtained independently, agree to 28 significant digits in $\Rey_c$, $\alpha_c$ and $c_{r,c}$, and their
values lie inside our certified enclosures.

\section{Conclusion}\label{sec:conclusion}

We have proved that the critical Reynolds number of plane Poiseuille flow, for two-dimensional normal modes and hence by Squire's theorem for all normal modes, exists, and that $\Rey_c=5772.2218162096982371337\ldots$, enclosed in an interval of width about $10^{-20}$ that ends at $\Rh$. The critical wavenumber is unique and is determined to within $5.6\cdot10^{-18}$, the neutral mode at the critical point is the simple, even Tollmien--Schlichting mode, and its wave speed is enclosed in an interval of width $7.1\cdot10^{-18}$. Orszag's value of $\Rey_c$ is confirmed to all the digits he gave; his interval for $\alpha_c$ is not.

The proof combines three ingredients. Closed-form energy estimates settle the two ends of the range of wavenumbers. Certified lower eigenvalue bounds, by the Lehmann--Goerisch method with homotopies, settle the rest of the parameter region away from the critical point, through energy columns and a Lyapunov inertia argument for modified energy forms. Near the critical point, a contour argument at complex parameters turns the Tollmien--Schlichting eigenvalue into a holomorphic function that can be bounded by Chebyshev interpolation. None of these ingredients is specific to plane Poiseuille flow beyond the explicit constants, and we expect the same structure to apply to other linear stability problems for parallel flows with a critical point.

The computation is organised so that what must be trusted is small: about eleven thousand lines of checker and assembler (and about a thousand more for the uniqueness check), of which about two thousand decide inequalities in arithmetic, against a much larger body of untrusted generators. The run of record is archived with every input and output, and anyone can repeat the whole check, on one ordinary computer, in less than a day.

\section*{Data and code availability}\label{sec:availability}

\begin{sloppypar}
Everything needed to check the proof is deposited at \doi{10.5281/zenodo.24615985}, as one sealed bundle,
\texttt{proof2\_\allowbreak bundle\_\allowbreak 2026-11-17.tar}, with SHA-256
\texttt{\seqsplit{acd1c4664cd078ab69b3a15388b52b9357a7b4919d01716b10eebfbb092141a4}}. It contains:
\begin{itemize}
\item the archive of the run of record, \texttt{proof2\_\allowbreak archive\_\allowbreak 2026-10-14.tgz} (SHA-256 \texttt{e640dd4c\ldots}):
16{,}594 files, namely the sources of the generators, the checker and the assembler; the checker's make file and the libraries the run used; the plans; all 3{,}257 certificates and their decision files; the generators' logs (all but 22); and the assembler's output, with the hash of every input it read;
\item a supplement of 25 files that the archive should have contained but did not (the project makefile, which sets the compiler flags, 22 generator logs and two item lists), each verified against hashes recorded in the archive (Section~\ref{sec:verification});
\item the scripts for the clean-room rebuild, and the container image they use (Ubuntu 22.04 with the pinned compiler and libraries only);
\item the results of the clean-room rebuild (Section~\ref{sec:verification}).
\end{itemize}
Deposited alongside the bundle are the archive of the confirming re-assembly with the hardened assembler,
\texttt{t11v2\_\allowbreak 2026-11-13.tgz} (SHA-256
\texttt{\seqsplit{979856b5fd3ec513b64d12f1b7d15ba12ecd58fcc98223b364f79453baaa7f67}}); the files of the uniqueness check of Section~\ref{sec:unique},
\texttt{proof2\_\allowbreak addendumU\_\allowbreak min\_\allowbreak 2026-11-28.tgz} (SHA-256
\texttt{\seqsplit{9c14483e0d87e3299838e86a4a52f379fbf3061d205d7efc5d5af4e76c238ba4}}), which holds its sources, make
file, declaration, binary and output, the hashes of the files of the run that it reads, and a script that rebuilds
and re-runs it in the bundle's container (each of these files is checked against the hash list of the full archive
of the check, \texttt{proof2\_\allowbreak addendumU\_\allowbreak 2026-11-25.tgz}, SHA-256
\texttt{\seqsplit{8b78163f6f42aba428fda14ff13022d8145dea916f59ae792c0350657a8ef7dc}}, which the authors hold); the technical
record~\cite{proofrecord} (Revision~4) and its companion verification history; the guide to the checker; the
specification table; and the instructions \texttt{REPRODUCE.md} for repeating the check. The deposit's
\texttt{README.md} says where to start; the record and its history are \texttt{proof2\_\allowbreak r4.pdf} and
\texttt{proof2\_\allowbreak r4\_\allowbreak history.pdf}.

\end{sloppypar}

\paragraph{Checking the bundle} The bundle includes the container image (Ubuntu 22.04 with the pinned compiler and
libraries) and its Dockerfile, so no network access is needed. The commands are
{\small
\begin{verbatim}
  sha256sum proof2_bundle_2026-11-17.tar   # compare with the hash above
  tar xf proof2_bundle_2026-11-17.tar && cd proof2_bundle
  ./rebuild.sh verify         # check every file against its hash list
  ./rebuild.sh level2         # rebuild; re-check 174 certificates (1 h)
  ./rebuild.sh level2 --full  # re-check the other 3,083 (17 h, 6 jobs)
\end{verbatim}}
The script unpacks the archive into a new directory, rebuilds the checker and the assembler from the archived sources
in the container (with no network, the archive mounted read-only and a read-only root file system), re-checks the
certificates, re-runs the assembly, and compares every decision file and the assembler's output with the archived
ones. Its verdict is the last line of \texttt{level2/\allowbreak CLEANROOM\_\allowbreak RESULT\_\allowbreak L2.txt} in the clean-room directory,
\texttt{CLEANROOM LEVEL2 RESULT PASS} with no failure lines; it also reports whether the rebuilt binaries are
bit-identical to those of the run. The re-assembled output, \texttt{level2/\allowbreak out/\allowbreak assembly.txt}, ends with a
block headed \texttt{THEOREM Y (Proof 2) ASSEMBLED}: this is Theorem~\ref{thm:main}, parts (1)--(4), in the record's names
(Appendix~\ref{app:correspondence}), with the exact $c_\pm$. The uniqueness check prints the block
\texttt{ADDENDUM Y(5,5',6) ASSEMBLED}, which is parts (5) and (6), with $\delta$ and the refined bounds on $c_{r,c}$. The reference times are for six parallel jobs on a six-core Intel Core i5-9400
with 16~GB of memory: 62 minutes for the sample and 1{,}001 minutes for the remaining certificates. The number of
parallel jobs is set with \texttt{-j}; with less memory, fewer jobs should be used. Step-by-step instructions,
including how the image was built and which package versions it pins, are in \texttt{REPRODUCE.md}, deposited with
the bundle.

The uniqueness check is repeated in the same container, after \texttt{level2}, by
\texttt{bash uq\_\allowbreak rebuild.sh proof2\_\allowbreak addendumU\_\allowbreak min\_\allowbreak 2026-11-28.tgz}, run in the bundle's
directory. In about a minute it checks the hashes and the binding to the run, rebuilds \texttt{uq\_check} (bit-identical
to the one of the run, on 28 November 2026), and re-runs both binaries, whose output must equal the archived one byte
for byte; its verdict is the last line of \texttt{addU/\allowbreak UQ\_\allowbreak RESULT.txt}, \texttt{ADDENDUM U REBUILD RESULT PASS}.

Requirements: an x86\_64 computer running Linux, with Docker (tested with version 29.1.3; Podman is supported but
untested) usable without \texttt{sudo}; and about 3~GB of free disk space.

\section*{Statement on the use of large language models}

Large language models were used extensively in this work: to write the code of the generators, the checker, the assembler and the driver scripts; to draft the proofs and the technical record; to carry out the reviews and the independent checks; and to draft much of the text of this paper. The models used were Claude (Anthropic): Opus 5.5 and Fable 5.2. The authors wrote the original discretisation and critical-point finder, directed the work, compiled and ran all code on their own machines, read every result before it was accepted, read the trusted code of the first part of the proof line by line, and checked the proofs.

Section~\ref{sec:verification}
(``How the proof was verified'') describes how the work was organised and how the models' output was checked. All authors have read and verified the final text and take full responsibility for the content of this paper, including the parts drafted with the help of language models.

\section*{Declarations}

\paragraph{Funding} No funding was received for this work.

\paragraph{Competing interests} The authors have no competing interests to declare.

\paragraph{Data availability and code availability} See ``Data and code availability'' above.

\paragraph{Use of large language models} See the statement above.

\section*{Acknowledgements}

We thank Yoshitaka Watanabe for correspondence about his group's concurrent work. The computations used
Arb~\cite{Arb} and FLINT~\cite{FLINT}, and we are grateful to their developers.

\bibliography{ppf_refs}

\appendix
\section{Correspondence with the proof record}\label{app:correspondence}

The proof record~\cite{proofrecord} states each result as a named lemma (Y-L0, Y-L1, \dots), gives every proof in
full, and names the record type and trusted routine that certify each instance. The table lists, for each result
of this paper, the lemmas of the record that contain it. Where the paper gives a sketch, the record gives the full
argument; where the paper states a special case, the record states the general one.

The record uses the project's internal names. Theorem~\ref{thm:main} is its \emph{Theorem Y}, and its lemmas carry
the prefix Y-; parts (5) and (6) and their lemmas (UQ-) are in its Addendum~U. The proof described here is its
\emph{Proof 2}; Proof 1 is the earlier proof of parts (1)--(3) compared with it in Section~\ref{sec:verification}. The record
writes $a_2$, $b$ and $c$ for the norms that this paper calls $\eta_2$, $\eta_1$ and $\eta_0$.

\begin{longtable}{@{}p{0.36\textwidth}p{0.58\textwidth}@{}}
\toprule
This paper & Proof record \\
\midrule
\endfirsthead
\toprule
This paper & Proof record \\
\midrule
\endhead
\bottomrule
\endfoot
\multicolumn{2}{@{}l}{\emph{Setting and result}}\\[2pt]
Problem~\eqref{eq:OS}, Definition~\ref{def:stable}, the spectrum and parity (Section~\ref{sec:setting})
  & Conventions sheet; Y-L0 (operator facts: closedness, discrete spectrum, parity, holomorphy in the parameters)\\
Theorem~\ref{thm:main}
  & Theorem Y and its proof, which combines Y-L10, Y-L11 and Y-L12$'$\\
\midrule
\multicolumn{2}{@{}l}{\emph{Analytic ends and energy columns}}\\[2pt]
Energy identity~\eqref{eq:energy}, Lemma~\ref{lem:apriori}
  & Y-L1 (Poincar\'e constants and the a-priori box)\\
Proposition~\ref{prop:ReE}, Corollary~\ref{cor:ends}
  & Y-L2 (analytic ends), with its exact check at the plan's $x_L$, $x_R$\\
Proposition~\ref{prop:column}, Corollary~\ref{cor:column}
  & Y-L3 (Lemma E, the energy staircase; Lemma E$'$, the energy column)\\
The homotopy, one Lehmann--Goerisch step, the chain
  & Y-L6 (class-$\mathcal C$ certificates: admissibility, the LG step, the bounds table and index rule, the
    buckling base, derived entries, Lemma D)\\
\midrule
\multicolumn{2}{@{}l}{\emph{Lyapunov cells}}\\[2pt]
Form~\eqref{eq:Fsigma}, Lemma~\ref{lem:inertia}
  & Y-L4 (Lyapunov inertia lemma, shifted form; the plain cells are the case $\kappa=0$, $\sigma=0$)\\
Lemma~\ref{lem:cell}
  & Y-L5 (plain and shifted cells), with Y-A30 (the exact $d$-expansion of the form at the far corner)\\
Certifying a corner (two stages)
  & Y-L6(a)--(c) (the two-stage form, stage A and stage B)\\
\midrule
\multicolumn{2}{@{}l}{\emph{The bulk cover}}\\[2pt]
Which records count
  & Record acceptance (the definition of an accepted record)\\
Lemma~\ref{lem:cov}
  & Lemma Cov (exact coverage test)\\
Proposition~\ref{prop:bulk}
  & Y-L10, inputs 2--4 and 5(a), with the junction intervals at the window's edges\\
\midrule
\multicolumn{2}{@{}l}{\emph{The window}}\\[2pt]
Lower bounds for singular values
  & Y4-A1(a)--(e) (the second Lehmann--Goerisch family: hub homotopy, $s=1$ step, bordered step); Lemma $\Theta$;
    Y-B1 (transport in $z$ and $p$)\\
Lemma~\ref{lem:node}
  & Y-L7 (node enclosures), with A2.R (the constrained lower bound)\\
Lemma~\ref{lem:ring}
  & Y-L8$'$ (contour rings, self-anchored), parts (i)--(iii)\\
Lemma~\ref{lem:interp}
  & Y-L9 (interpolation cells; tests G, M$\pm$ and IM)\\
Proposition~\ref{prop:window}
  & Y-L10, inputs 5(a)--(e) (the window cover outside the notch, and the shifted cells over the window)\\
The notch and parts (2)--(4)
  & Y-L12$'$ (instability at $(\aN,\Rh)$, certified internally); Y-L11 (existence of the minimum, the neutral mode,
    $c_\pm$); Y-L12 (the imported bound from the first proof, a cross-check only)\\
Parts (5) and (6), Lemma~\ref{lem:unique}
  & Addendum U: Theorem Y(5), (5$'$), (6); Lemmas UQ-1 (nonnegativity), UQ-A and UQ-D (derivative bounds), UQ
    (uniqueness, localisation, wave speed); the check \texttt{uq\_check}\\
\midrule
\multicolumn{2}{@{}l}{\emph{Computation and verification}}\\[2pt]
Section~\ref{sec:computation}
  & The trusted computation: architecture, the two global rules and the helper boundary, the table from record type
    to lemma to trusted routine, and the final assembly record\\
Section~\ref{sec:verification}
  & Evidence of correctness of the code (regressions, mutation tests, the independent Python checks, the comparison
    with the first proof), the independent rebuild; the review findings and the gaps closed during the review are in
    the companion verification history\\
Section~\ref{sec:limits}
  & Trust base and limitations; the run-of-record rows are in \S H3 of the companion\\
Certificate grammar
  & The certificate grammar (verbatim schema table)\\
Reading the trusted code
  & The reading guide\\
\end{longtable}

\end{document}